\documentclass[11pt]{article}
\usepackage{graphicx,amsthm,graphicx,fancyhdr,mathrsfs}
\usepackage{amsfonts}
\usepackage{amsmath}
\usepackage{amssymb}
\usepackage{url}
\usepackage{tikz}
\usepackage{pgfplots}
\pgfplotsset{compat=1.18}
\usepackage{ulem}
 \usepackage[colorlinks=true,citecolor=blue]{hyperref}
\usepackage{fancyhdr}
\usepackage{indentfirst}
\usepackage{enumerate}
\usepackage{amsthm}
\usepackage{color}
\usepackage{comment}
\usepackage{dsfont}
\usepackage{natbib}
\usepackage[misc]{ifsym}
\usepackage[toc,page]{appendix}
\usepackage{multirow}
\usepackage{float}
\usepackage{bm}
\usepackage{booktabs}
\usepackage{todonotes}
\usepackage[font=scriptsize]{caption} 
\usepackage{subcaption}

\def\d{\,\mathrm{d}}

\newcommand{\ES}{\mathrm{ES}}
\newcommand{\Q}{\mathbb{Q}}

\newcommand{\ex}{\mathrm{Ex}}
\newcommand{\exd}{\mathrm{Ex}^{\mathbb P,\mathbb Q}}

\newcommand{\E}{\mathbb{E}}
\newcommand{\R}{\mathbb{R}}

\newcommand{\M}{\mathcal{M}}

\newcommand{\p}{\mathbb{P}}
\renewcommand{\P}{\mathbb{P}}

\newcommand{\id}{\mathds{1}}

\renewcommand{\ge}{\geqslant}
\renewcommand{\le}{\leqslant}
\renewcommand{\geq}{\geqslant}
\renewcommand{\leq}{\leqslant}
\newcommand{\esssup}{\mathrm{ess\mbox{-}sup}}
\newcommand{\essinf}{\mathrm{ess\mbox{-}inf}}

\theoremstyle{plain}
\newtheorem{theorem}{Theorem}[section]

\newtheorem{lemma}{Lemma}[section]
\newtheorem{proposition}{Proposition}[section]
\theoremstyle{definition}
\newtheorem{definition}{Definition}[section]

\newtheorem{remark}{Remark}[section]

\numberwithin{equation}{section} \numberwithin{theorem}{section}
\numberwithin{proposition}{section}

\DeclareMathOperator*{\argmin}{arg\,min}

\usepackage{tikz}

\renewcommand{\cite}{\citet}

\makeatletter
\DeclareRobustCommand{\bsquare}{%
	\mathop{\vphantom{\sum}\mathpalette\bigstar@\relax}\slimits@
}

\newcommand{\bigstar@}[2]{%
	\vcenter{%
		\sbox\z@{$#1\sum$}%
		\hbox{\resizebox{.9\dimexpr\ht\z@+\dp\z@}{!}{$\m@th\dsquare$}}%
	}%
}
\makeatother

\usepackage[onehalfspacing]{setspace}

\newcommand{\dsquare}{\mathop{  \square} \displaylimits}

\begin{document}

	\title{Optimal insurance design with expectiles and heterogeneous beliefs}

	\author{ Xia Han\thanks{School of Mathematical Sciences and LPMC, Nankai University, Tianjin, China 
    \Letter~\texttt{xiahan@nankai.edu.cn}} \and Liyuan Lin\thanks{Department of Econometrics and Business Statistics, Monash University,  Australia.   \Letter\texttt{liyuan.lin@monash.edu}} \and Jiacong Wang\thanks{School of Mathematical Sciences, Nankai University, China. \Letter~\texttt{2120240092@mail.nankai.edu.cn}}}
	\maketitle 
	
	\begin{abstract}
		
This paper studies optimal insurance design under expectile-based risk preferences and heterogeneous beliefs. As a first contribution, we establish new variational representations for expectiles and duet expectiles, converting their implicit balance equations into scalar-threshold optimization problems. For a fixed threshold, the resulting infinite-dimensional insurance problem admits a layerwise characterization through the marginal retention function. As a benchmark, we revisit the classical expectile model and recover the stop-loss solution. We then consider duet expectiles, under which upper and lower partial deviations are evaluated under different probability measures. The optimal marginal retention is characterized by a threshold rule driven by the relative tail-belief ratio. This structure allows for multi-layer contracts when the ratio is nonmonotone. In particular, a decreasing ratio yields a limited stop-loss contract, whereas an increasing ratio leads to a standard stop-loss contract. We further study belief heterogeneity in premium pricing, where the retained loss is evaluated by an expectile while the ceded loss is priced under a different probability measure. We obtain a general characterization of the optimal contract and specialize the results to distortion premium principles. Concave distortions can generate limited stop-loss contracts, whereas convex distortions lead to standard stop-loss contracts. Numerical examples illustrate how belief heterogeneity, the expectile level, safety loading, and distortion pricing affect the optimal insurance structure.

        \vspace{5mm}
	\end{abstract} 
	
  \vspace{5mm}

	\section{Introduction}
 \label{sec:intro}

 Optimal risk transfer is a fundamental problem in insurance and financial
risk management. A decision maker exposed to a nonnegative loss $X$
transfers part of the loss through an indemnity function $f$, thereby
reducing the retained loss at the cost of an insurance or reinsurance
premium. The resulting optimization problem balances the risk of the
retained position against the cost of transferring loss layers. Classical
results of \citet{B60} and \citet{A74} establish the optimality
of deductible-type contracts under  expected-utility criteria
and the expected-value premium principle. Since then, optimal insurance
design has been studied under a wide range of preference functionals,
premium principles, and admissibility conditions; see, among others, \citet{Y99},
\citet{CTWZ08}, \citet{C10}, \citet{Assa15}, \citet{BHYZ15},
\citet{ZWTA16}, and \citet{ABCHK17}, as well as the review of
\citet{CC20}. More recently, further extensions and developments have been considered in
\citet{ALMY23}, \citet{CLYZ24}, \citet{JXZ24}, 
\citet{BCHW25}, and \citet{BJZ26}.

In this paper, risk preferences are modeled by expectiles. Introduced by
\citet{NP87}, expectiles are determined by an asymmetric balance between
the expected upper and lower deviations from a reference level.
\citet{BKMG14} establish their fundamental properties as risk
measures, and \citet{Z16} shows that expectiles are the only elicitable
coherent risk measures. Their risk-management interpretation and
connections with partial moments are further discussed by
\citet{BDB17}. Expectiles have also received attention in the study of
risk aggregation and dependence uncertainty; see \citet{WBT15} and \citet{HCM24}.
In insurance applications, \citet{CW16} study optimal reinsurance under
expectile preferences and general convex premium principles, and 
\citet{XLMZ23} consider distributionally robust expectile-based
reinsurance.

Classical expectiles evaluate both deviations under a common probability
measure.  Recently,
\citet{BMWW24} introduce the duet expectile and establish its axiomatic
foundation through preferences satisfying disappointment concordance. This
characterization provides a normative basis for evaluating the two
deviations under different probability measures. More precisely, the lower
deviation is assessed under a reference measure $\mathbb P$, whereas the
upper deviation is assessed under another measure $\mathbb Q$. The duet
expectile therefore incorporates different probabilistic assessments of
ordinary and extreme losses within a single risk functional.

This formulation is related to the literature on optimal insurance and
risk sharing under heterogeneous beliefs, although the source of
heterogeneity is conceptually different. Existing studies typically assume
that different contracting parties hold different beliefs about the same
underlying loss. In static insurance models, \citet{G17} obtains
variable-deductible contracts under compatible heterogeneous beliefs,
whereas \citet{C19} imposes a moral-hazard-free marginal indemnity
constraint and characterizes conditions under which a straight deductible
remains optimal. \citet{CZ20} and \citet{J22} further incorporate
incentive compatibility and study the resulting optimal or Pareto-optimal
contracts. Heterogeneous beliefs have also been considered in
mean--variance insurance design by \citet{CJZ23}, under prudent preferences
by \citet{GJR23}, and in bilateral risk sharing by \citet{BG20} and
\citet{L20}. 

Related dynamic reinsurance studies also allow the insurer and reinsurer
to evaluate the underlying loss under different probability measures.
\citet{MWZZ22} study optimal reinsurance under exponential utility and
derive incentive-compatible contracts, while \citet{MWZ24} adopt
Lundberg-exponent maximization and develop a piecewise-modification method
under more general belief specifications. \citet{GHW26} consider a
time-consistent mean--variance criterion and characterize the resulting
equilibrium reinsurance strategies under belief heterogeneity.

Despite this growing literature, optimal insurance design under
expectile-based preferences and heterogeneous beliefs has not yet been
systematically studied. This gap raises two related questions. First, how
does belief heterogeneity within the risk evaluation of a single decision
maker, as represented by a duet expectile, affect the optimal allocation
of loss layers? Second, how does the optimal contract change when belief
heterogeneity instead arises between contracting parties through premium
pricing? This paper addresses both questions.

The analysis presents a mathematical difficulty because expectiles and
duet expectiles are defined implicitly through balance equations, whereas
the decision variable is an indemnity function belonging to an
infinite-dimensional admissible class. 
To address this difficulty, we derive variational representations of
expectiles and duet expectiles that reduce the insurance problem to a
scalar threshold optimization and a layerwise analysis of the retention
function. For each fixed threshold, an admissible retention can be
represented through its marginal retention rate. The resulting objective
can then be analyzed by comparing the marginal effects of retaining each
loss layer. After the optimal layerwise structure is identified, the
original problem reduces to a finite-dimensional or one-dimensional
outer optimization problem. This approach is related to the marginal
indemnification function method of \citet{Assa15} and \citet{ZWTA16}. 
Our main contributions are summarized as follows.

\begin{enumerate}[(i)]
\item We establish new variational representations for classical and
duet expectiles (Propositions~\ref{pro:1} and~\ref{pro:11}). These
representations replace the implicit balance equations defining
expectiles with optimization problems over a scalar threshold and
constitute one of the main theoretical contributions of this paper. They
provide a direct and tractable approach to optimization problems involving
expectiles.  We completely
solve the classical expectile-based insurance problem under the
expected-value premium principle, and  an optimal indemnity is a
stop-loss contract with its threshold characterized explicitly (Theorem~\ref{thm1}). This
recovers the corresponding result of \citet{CW16}, who use a dominating
layer strategy under general convex premium principles. In contrast, our
variational representation leads directly to a marginal-layer analysis
followed by a one-dimensional threshold optimization. Beyond the insurance
problems considered here, the representations may also be useful for
expectile-based optimization in distributionally robust optimization,
risk sharing, and portfolio selection.

\item We study optimal insurance when the retained loss is evaluated
by a duet expectile.   A general layerwise characterization of
the optimal marginal retention is given in Theorem~\ref{thm2}, in which the retention decision at each
loss layer is governed by a threshold rule involving the relative
tail-belief ratio
$
r(t)
=
{S_X^{\mathbb Q}(t)}/
     {S_X^{\mathbb P}(t)},
$
where $S_X^{\mathbb P}$ and $S_X^{\mathbb Q}$ are the survival
functions of $X$ under the probability measures $\mathbb P$ and
$\mathbb Q$, respectively. We then specialize the general characterization to two economically
interpretable cases. An increasing $r$ means that $\mathbb Q$ assigns
progressively greater relative weight than $\mathbb P$ to more extreme
losses, whereas a decreasing $r$ means that it assigns progressively
less relative weight to the upper tail. We show
that, when $r$ is decreasing, the optimal indemnity is  a
limited stop-loss contract that covers only an intermediate loss layer (Proposition~\ref{prop:5}), and when $r$ is increasing, the optimal
indemnity is a standard stop-loss contract that transfers the upper tail (Proposition~\ref{prop:6}).
The numerical results in Section~\ref{sec:6.1} illustrate these theoretical
findings. 

\item We examine a distinct channel of belief heterogeneity arising
through premium pricing. The retained loss is evaluated by an expectile
under the decision maker's probability measure, whereas the ceded loss is
priced under another probability measure. We provide
a general layerwise characterization of the optimal retention and show
that the infinite-dimensional contract problem can be reduced to a
finite-parameter threshold problem (Theorem~\ref{thm:5.1}). When the pricing measure is generated
by a survival distortion, we yield explicit contract forms (Propositions~\ref{prop:concave-distortion}
and~\ref{prop:5.3}). A concave distortion
leads to  a limited stop-loss contract that transfers only
an intermediate loss layer, whereas a convex distortion leads to a
standard stop-loss contract that transfers the upper tail.
The numerical results in Section~\ref{sec:6.2} further show how the pricing
rule affects the optimal contract. 
Under additional conditions, we can further combine the two
channels of belief heterogeneity in a unified model, allowing the lower
and upper deviations to be evaluated under different probability measures
and the ceded loss to be priced under a third measure (Remark \ref{rem:5.2}).
\end{enumerate}

The remainder of the paper is organized as follows. Section~\ref{sec:2}
introduces expectiles, establishes their variational representation, and studies
the classical expectile-based insurance problem under the expected-value premium
principle.  Section~\ref{sec:4} analyzes optimal insurance
under duet expectiles. Section~\ref{sec:5} considers heterogeneous beliefs in
premium pricing and derives explicit contract forms under distortion
premium principles. Section~\ref{sec:6} presents numerical illustrations, and
Section~\ref{sec:7} concludes. All proofs are collected in the appendix.

\section{Optimal insurance with expectiles}\label{sec:2}
In this section, we provide  an alternative method to that of \cite{CW16} for solving the optimal insurance problem with expectiles under the expected-value premium principle. This method will later be extended to the optimal insurance problem with duet expectiles.

\subsection{Expectiles and a new representation}
\label{sec:setup} 
Let $(\Omega,\mathcal G,\mathbb P)$ be a probability space. Throughout the paper, random variables represent losses at a fixed future time. For $p\in(0,\infty)$, let $L^p=L^p(\Omega,\mathcal G,\mathbb P)$ be the set of random variables $X$ such that $\mathbb E[|X|^p]<\infty$, where $\E=\E^\P$ denotes the expectation under $\P$. We further write
$
L_+^p
:=
\{X\in L^p:X\ge0\ \mathbb P\text{-a.s.}\}$
for the set of nonnegative random variables in $L^p$.  We write $X\sim F_X$ if $X$ has distribution function $F_X$, and denote its survival function by $S_X=1-F_X$. Throughout, the terms ``increasing'' and ``decreasing'' are understood in the weak sense. 
For $x,y\in\R$, write $x\wedge y=\min\{x,y\}$, $x\vee y=\max\{x,y\}$, $(x)_+=\max\{x,0\}$ and $(x)_-=\max\{-x,0\}$, and denote by $\id_A$ the indicator function of a set $A$. For any interval $I\subseteq\mathbb{R}$, we adopt the
convention
$
\sup_{I} \varnothing := \inf I$ and
$\inf_{I} \varnothing := \sup I,
$
whenever the supremum or infimum is taken over a subset of $I$. For parameters taking values in $[0,\infty]$, we use the conventions $\infty\cdot 0=0$, $1/0=\infty$ and $1/\infty=0$. 

For a  confidence level $\alpha\in(0,1)$,   the expectile of a loss random variable $X\in L^2$, denoted by $\ex_\alpha(X)$, is the unique
minimizer of the asymmetric quadratic loss
\begin{equation} \label{eq:expectile}
\ex_\alpha(X) = \argmin_{x\in\mathbb R} \left\{ \alpha\,\mathbb E[(X-x)_+^2] + (1-\alpha)\,\mathbb E[(X-x)_-^2] \right\}.
\end{equation}
 By the first-order condition, $\ex_\alpha(X)$ is equal to the unique number $t$ satisfying
\begin{equation} \label{eq:ex}
\alpha\,\mathbb E[(X-t)_+] = (1-\alpha)\,\mathbb E[(t-X)_+].
\end{equation}
Since \eqref{eq:ex} is well defined for every $X\in L^1$, we take \eqref{eq:ex} as the definition of $\ex_\alpha(X)$ on $L^1$. The following proposition gives a variational representation of expectiles. 

\begin{proposition} \label{pro:1}
Let $X\in L^1$ and  define $\beta={(2\alpha-1)}/{(1-\alpha)}$.
\begin{itemize}
\item[(i)] If $\alpha\in[1/2,1)$, then
\begin{equation} \label{ex}
\ex_\alpha(X) = \inf_{d\in\mathbb R} \left\{ \left( \mathbb E[X]+\beta\,\mathbb E[(X-d)_+] \right)\vee d \right\}.
\end{equation}
\item[(ii)] If $\alpha\in(0,1/2)$, then
\begin{equation} \label{ex2}
\ex_\alpha(X) = \inf_{d\in\mathbb R} \left\{ \left( \mathbb E[X]+\frac{\beta}{1+\beta}\,\mathbb E[(d-X)_+] \right)\vee d \right\}.
\end{equation}
\end{itemize}
In both cases, the infimum is attained at $d=\ex_\alpha(X)$.
\end{proposition} 

If $X\ge0$ a.s., the infima in \eqref{ex} and \eqref{ex2} can be further restricted to $d\ge0$.
We build on representations \eqref{ex} and \eqref{ex2} for the optimal insurance problem with expectiles in Section \ref{sec:3}. In contrast to the implicit equation \eqref{eq:ex}, \eqref{ex} and \eqref{ex2}
express expectiles as the value of minimization problems
over a single threshold parameter $d$. Therefore, the optimal insurance problem can be separated into
two steps: first determine the optimal contracts with the objective functions from \eqref{ex} and \eqref{ex2} for a 
fixed $d$, and then optimize over $d$.

Since
$ \beta={(2\alpha-1)}/{(1-\alpha)} $
is strictly increasing in $\alpha\in(0,1)$ and takes values in $(-1,\infty)$, the case $\alpha=1/2$ corresponds to $\beta=0$, while $\alpha>1/2$ and $\alpha<1/2$ correspond to $\beta>0$ and $\beta<0$, respectively. In particular,
 if $X$ is non-degenerate, then
$$
\ex_\alpha(X)>\mathbb E[X]\quad \text{for } \alpha>1/2,
\qquad
\ex_\alpha(X)<\mathbb E[X]\quad \text{for } \alpha<1/2.
$$
In fact, when $\alpha>1/2$, we have 
\begin{equation}\label{ex:rep}
\ex_\alpha(X) = \mathbb E[X] + \beta\,\mathbb E[(X-\ex_\alpha(X))_+].
\end{equation}
That is, the expectile equals the mean loss plus a positive loading on the upper partial moment, which is interpreted as a risk loading in insurance and financial risk management.  Therefore, in the optimal insurance problem with expectiles studied in
Section \ref{sec:3}, we focus on the case 
$\alpha>1/2$, or equivalently $\beta>0$.

\subsection{Characterization of the optimal insurance contract}\label{sec:3}

We consider a standard insurance setting in which a policyholder faces a nonnegative
loss random variable $X$. Let
$
M:=\esssup X\in(0,\infty]
$
be the essential supremum of $X$.

An insurance contract is described by an indemnity function
$f:[0,\infty)\to [0,\infty)$, where $f(x)$ represents the ceded loss when the
realized loss is $x$. The corresponding retained loss is defined by
$
R_f(x):=x-f(x).
$
We consider indemnity functions $f$ belonging to the admissible class
\begin{equation}
\label{eq:I}
\mathcal F
=
\left\{
f:[0,\infty)\to[0,\infty):
f(0)=0,\ 
0\le f(x)-f(y)\le x-y,\ 
0\le y\le x<\infty
\right\}.
\end{equation}
The constraint $0\le f(x)-f(y)\le x-y$ guarantees that the indemnity increases in the realized loss and that the increase in indemnity is less than the increment of realized loss; hence, the insured does not have an incentive to under- or overreport the loss, ruling out ex post moral hazard risk.

Since  $f\in\mathcal F$ is increasing and $1$-Lipschitz continuous, its retained loss $R_f$ is also increasing and $1$-Lipschitz continuous, i.e., $R_f \in \mathcal{F}$. Conversely, $x\mapsto x-R(x)$ belongs to $\mathcal F$ for every $R\in\mathcal F$. 
Every $R \in \mathcal{F}$ is
absolutely continuous  and hence admits the marginal representation
\begin{equation}
\label{eq:marginal-retention}
R(x)=\int_0^x q(t)\,\mathrm dt,
\qquad x\ge0,
\end{equation}
for a measurable function $q: [0,\infty) \to [0,1]$; see, e.g.,
 \cite{Assa15} and \citet{ZWTA16}. We call $q$
 the marginal retention function and  $1-q$ the corresponding marginal indemnity function.
Two commonly used families of retention functions are 
\begin{equation}\label{eq:UW}
U_m(x):=x\wedge m
\qquad\text{and}\qquad
W_{d,m}(x):=x\wedge d+(x-m)_+,
\qquad x\ge0.
\end{equation}
where  $0\le d\le m\le\infty$.
The retention $U_m$ corresponds to the stop-loss indemnity $(x-m)_+$, and $W_{d,m}$ corresponds to the limited stop-loss indemnity $(x-d)_+-(x-m)_+$. Note that $U_\infty(x)=W_{d,d}(x)=x$, which corresponds to no insurance.

For a given contract $f$, the policyholder's terminal loss is
\begin{equation}
\label{eq:T_f}
T_f(X)=X-f(X)+\Pi(f(X)),
\end{equation}
where $\Pi$  is  the premium functional.
We use the expected-value premium principle
$$
\Pi(f(X))=(1+\theta)\mathbb E[f(X)],
$$
where $\theta\ge0$ is the safety loading.  The policyholder's optimization problem is
\begin{equation}
\label{eq:obj_general}
\inf_{f\in\mathcal F}\ex_\alpha(T_f(X)).
\end{equation}

Proposition~\ref{pro:1} allows us to solve the optimization problem with a direct marginal-layer analysis. For $d\ge0$ and $R\in\mathcal F$, define
\begin{equation}\label{eq:H-expectile}
H_1(d;R)=-\theta\,\mathbb E[R(X)]+\beta\,\mathbb E[(R(X)-d)_+],
\qquad
H_2(d;R)=d-(1+\theta)\mathbb E[R(X)],
\end{equation}
and
\begin{equation}\label{eq:L0}
\Delta(d;R):=H_1(d;R)-H_2(d;R)=\E[R(X)]+\beta\E[(R(X)-d)_+]-d.
\end{equation}

\begin{lemma}
\label{lem1}
Let $\alpha\in(1/2,1)$. For any $X \in L^1_+$, \eqref{eq:obj_general} is equivalent to 
\begin{equation}\label{eq:obj_variationalR}
\inf_{d\in [0, \mathrm{Ex}_\alpha(X)]}\inf_{R\in\mathcal F}
\left\{
H_1(d;R)\vee H_2(d;R)
\right\}.
\end{equation}
That is, 
 $f$  solves  \eqref{eq:obj_general} if and only if  there exists a $d^* \in [0, \ex_\alpha(X)]$ such that $(d^*, R_f)$ solves \eqref{eq:obj_variationalR}.
\end{lemma}

The next result expresses the upper partial moment of the retained loss in terms of
the marginal retention function.

\begin{proposition}\label{prop:representation}
Let $R \in \mathcal{F}$ with marginal retention function $q$. For any $d\geq0$, we have
\[
\E[(R(X)-d)_+]
=\int_0^M \id_{\{R(t)\ge d\}} q(t)S_X(t)\,\mathrm dt.
\]
\end{proposition}

Using the representation above, we can characterize the structure 
of an optimal retention strategy.
\begin{proposition}\label{prop:2}
Fix $d\in[0,M]$. 
For every $R\in\mathcal F$, there exists
$\widehat R\in\mathcal F$ such that
$$
H_1(d;\widehat R)\vee H_2(d;\widehat R)\le H_1(d;R)\vee H_2(d;R),
$$
where
$$
 \widehat R
 =U_m\id_{\{\beta>\theta\}}
 +U_\infty\id_{\{\beta\le\theta\}}.
$$
 for some  $m\in[d,M]$.
\end{proposition}

Proposition~\ref{prop:2} shows that it suffices to restrict attention to retention functions of limited-loss form.
Hence, we can reduce the set $\mathcal{F}$ in the optimization problem \eqref{eq:obj_variationalR} to the stop-loss indemnity $U_m$.
Therefore, the infinite-dimensional optimization problem can be reduced to a two-dimensional optimization problem with variables $d$ and $m$. The following theorem gives the optimal retention level.

\begin{theorem}\label{thm1}
An optimal solution to problem \eqref{eq:obj_variationalR} is given by
\[
R^*=U_{m^*}\id_{\{\beta>\theta\}}
      +U_\infty\id_{\{\beta\le\theta\}}.
\]
and
\begin{equation}\label{eq:d_star}
d^*
=
\sup\left\{
d\in[0,\ex_\alpha(X)]:
F_X(d)
\le
\frac{\theta(1+\beta)}
{\beta(1+\theta)}
\right\}.
\end{equation}
Here  $m^*\in[d^*,M]$ is a solution to
\begin{equation}\label{eq:m_star}
(1+\beta)\mathbb E[X\wedge m^*]
=
d^*+\beta\mathbb E[X\wedge d^*].
\end{equation}
\end{theorem}

\begin{remark}
In Theorem 3.2 of \cite{CW16}, it is shown that if the convex premium principle satisfies translation invariance, or if the premium is given by the expected-value premium principle, then a one-layer stop-loss insurance contract solves the optimal insurance problem. In our paper, we further simplify the optimal strategy under the expected-value premium principle into a stop-loss $f^*(x)=(x-m^*)_+$ form with only one free parameter.
\end{remark}

\section{Optimal insurance  under a  duet expectile}\label{sec:4}

In this section, we extend the classical expectile by allowing the lower and
upper deviations of a loss to be evaluated under different probability
measures. Let
$
\mathcal M=\mathcal M(\Omega,\mathcal G)
$
denote the set of all probability measures on $(\Omega,\mathcal G)$. We assume
that the lower deviation is evaluated under the reference probability measure
$\mathbb P$, whereas the upper deviation is evaluated under another probability
measure $\mathbb Q\in\mathcal M$. Accordingly, we work on the space
$
\mathcal X:
=
L_+^{1}(\Omega,\mathcal G,\mathbb P)
\cap
L_+^{1}(\Omega,\mathcal G,\mathbb Q).
$
This leads to the notion of a \textit{duet expectile}, as introduced in
Theorem~1 of \cite{BMWW24}.

\begin{definition}\label{def:1}
Let $\mathbb P,\mathbb Q\in\mathcal M$, $\alpha\in(0,1)$, and
$X\in\mathcal X$. The duet expectile of $X$ is defined by 
$$
\exd_\alpha(X)
=
\inf\left\{
x\in\mathbb R_+:
\alpha\,\mathbb E^{\mathbb Q}\!\left[(X-x)_+\right]
=
(1-\alpha)\,\mathbb E^{\mathbb P}\!\left[(x-X)_+\right]
\right\}.
$$
\end{definition}
Under general probability measures $\p$ and $\Q$, the equation
\begin{equation}\label{eq:ex0}
\alpha\,\mathbb E^{\mathbb Q}[(X-x)_+]
=
(1-\alpha)\,\mathbb E^{\mathbb P}[(x-X)_+]
\end{equation}
may admit multiple solutions. We first provide a mild condition that guarantees the existence and uniqueness.
We say $\p, \Q \in \mathcal{M}$ are {\it{mutually singular}} if there exists $A \in \mathcal G$ such that $\p(A)=1$ and $\Q(A)=0$.
\begin{proposition}\label{pro:unique}
Suppose $\p$ and $\Q$ are not mutually singular. Then $\ex_\alpha^{\p,\Q}(X)$ is the unique solution of \eqref{eq:ex0}.
\end{proposition}

The condition that $\p$ and $\Q$ are not mutually singular is mild and rules out complete separation of the two probability measures.   It is weaker than mutual absolute continuity, which is imposed in \citet[Proposition~6]{BMWW24} in connection with strict monotonicity. 
In particular, the condition holds automatically when
$\mathbb P$ and $\mathbb Q$ are equivalent.
When $\mathbb P=\mathbb Q$, the duet expectile reduces to the classical
expectile defined in \eqref{eq:expectile}.

Parallel to Proposition \ref{pro:1}, we provide an alternative representation of the duet expectile in two special cases.
\begin{proposition}\label{pro:11}
Let $X\in\mathcal X$ and $\alpha\in(0,1)$.
\begin{itemize}
\item[(i)] If
$
\alpha \mathbb Q(X>t)
\ge
(1-\alpha)\mathbb P(X>t)$ for $
0\le t\le \exd_\alpha(X),
$
then
\begin{equation}\label{ex11}
\exd_\alpha(X)
=
\inf_{d\ge 0}
\left\{
\left(
\mathbb E^\mathbb P[X]
+\frac{\alpha}{1-\alpha}
 \mathbb E^\mathbb Q\big[(X-d)_+\big]
-\mathbb E^\mathbb P\big[(X-d)_+\big]
\right)\vee d
\right\}.
\end{equation}

\item[(ii)] If
$
\alpha \mathbb Q(X\le t)
\le
(1-\alpha)\mathbb P(X\le t)$ for $
0\le t\le \exd_\alpha(X),
$
then
\begin{equation}\label{ex22}
\exd_\alpha(X)
=
\inf_{d\ge 0}
\left\{
\left(
\mathbb E^\mathbb Q[X]
+\mathbb E^\mathbb Q\big[(d-X)_+\big]
-\frac{1-\alpha}{\alpha}
 \mathbb E^\mathbb P\big[(d-X)_+\big]
\right)\vee d
\right\}.
\end{equation}
\end{itemize}
In both cases, the infimum is attained at $d=\exd_\alpha(X)$.
\end{proposition}

Although we restrict attention to nonnegative losses in the insurance
problems, the duet expectile can be naturally extended to
all random variables in
$
L^1(\Omega,\mathcal G,\P)\cap
L^1(\Omega,\mathcal G,\Q)
$
by the same infimum convention, with $x\in\mathbb R$, applied to the balance equation \eqref{eq:ex0}.
The following fundamental properties hold on this larger space; see
Propositions~5 and~7 of \cite{BMWW24}. We say $\alpha\Q\ge(1-\alpha)\P$ if $\alpha\Q(A)\ge(1-\alpha)\P(A)$ for any $A\in\mathcal G$.
\begin{proposition}\label{prop:basic}
Let $\P,\Q\in\mathcal M$ and $\alpha\in(0,1)$.
For
$
X,Y\in
L^1(\Omega,\mathcal G,\P)
\cap
L^1(\Omega,\mathcal G,\Q),
$
the duet expectile $\ex_\alpha^{\P,\Q}$ satisfies the following properties.

\begin{enumerate}[(i)]
\item \textit{Monotonicity.} If  $Y\ge X$ $\P$- and $\Q$-a.s., then
$
\ex_\alpha^{\mathbb P,\mathbb Q}(Y)
\ge
\ex_\alpha^{\mathbb P,\mathbb Q}(X).
$

\item \textit{Translation invariance.} For any 
$c\in\mathbb R$,
$
\ex_\alpha^{\mathbb P,\mathbb Q}(X+c)
=
\ex_\alpha^{\mathbb P,\mathbb Q}(X)+c.
$

\item \textit{Positive homogeneity.} For any 
$\lambda\ge0$,
$
\ex_\alpha^{\mathbb P,\mathbb Q}(\lambda X)
=
\lambda \ex_\alpha^{\mathbb P,\mathbb Q}(X).
$

\item \textit{Convexity.} If
$\alpha\mathbb Q\ge(1-\alpha)\mathbb P$, then for all
 $\lambda\in[0,1]$,
$
\ex_\alpha^{\mathbb P,\mathbb Q}(\lambda X+(1-\lambda)Y)
\le
\lambda \ex_\alpha^{\mathbb P,\mathbb Q}(X)
+
(1-\lambda)\ex_\alpha^{\mathbb P,\mathbb Q}(Y).
$

\item \textit{Expectation lower bounds.} If  $\alpha\mathbb Q\ge(1-\alpha)\mathbb P$, then 
$
\ex_\alpha^{\mathbb P,\mathbb Q}(X)\ge \mathbb E^\mathbb P[X]$ and $
\ex_\alpha^{\mathbb P,\mathbb Q}(X)\ge \mathbb E^\mathbb Q[X].
$

\item \textit{Symmetry.} If equation \eqref{eq:ex0}
admits a unique solution, then
$
\ex_\alpha^{\mathbb P,\mathbb Q}(X)
=
-\ex_{1-\alpha}^{\mathbb Q,\mathbb P}(-X).
$
\end{enumerate}
\end{proposition}
As discussed in Section~\ref{sec:setup}, a risk measure for a loss random variable is typically required to dominate the expected loss to allow risk loading. In line with this principle, we focus on the  condition $ \alpha\mathbb Q\ge (1-\alpha)\mathbb P$, where 
the duet expectile dominates the expectation under both $\p$ and $\Q$ as shown in Proposition~\ref{prop:basic}(v). The condition $\alpha\mathbb Q\ge(1-\alpha)\mathbb P$  implies $\alpha\ge 1/2$. Moreover, $\p$ and $\Q$ are not mutually singular under the condition; hence, the duet expectile is the unique solution of \eqref{eq:ex0} by Proposition \ref{pro:unique}. In this case, the duet expectile admits the representation in \eqref{ex11}.

Denote $M_{\mathbb Q}:=\esssup_{\mathbb Q}X$ and  $M_{\mathbb P}:=\esssup_{\mathbb P}X$. Under the condition 
 $\alpha\mathbb Q\ge(1-\alpha)\mathbb P$, we have $M_\Q\ge M_\p$.
We  study the policyholder's optimization problem under the duet expectile
criterion:
\begin{equation}\label{eq:obj_general1}
\inf_{f\in\mathcal F}
\ex^{\mathbb P,\mathbb Q}_\alpha\big(T_f(X)\big),
\end{equation}
where 
$
T_f(X)
=X-f(X)+(1+\theta)\mathbb E[f(X)]
$. In what follows, expectations under the reference measure $\mathbb P$ are written without superscripts; that is, $ \mathbb E[\cdot]=\mathbb E^{\mathbb P}[\cdot]. $

We keep the notation $H_1$, $H_2$ and $\Delta$ of Section~\ref{sec:3} for their counterparts under the duet expectile. For $d\ge0$ and $R\in\mathcal F$, let
\begin{align}
H_1(d;R)
&=
-\theta\,\mathbb E[R(X)]
-\mathbb E[(R(X)-d)_+]
+
\frac{\alpha}{1-\alpha}\mathbb E^{\mathbb Q}\!\left[(R(X)-d)_+\right],
\label{eq:H1-duet}
\\
H_2(d;R)
&=
d-(1+\theta)\mathbb E[R(X)],
\label{eq:H2-duet}
\end{align}
and
\begin{equation}\label{eq:f-s}
\Delta(d;R):=H_1(d;R)-H_2(d;R)=\frac{\alpha}{1-\alpha}
\E^\Q[(R(X)-d)_+]
-
\E[(d-R(X))_+].
\end{equation}
Since $\alpha/(1-\alpha)-1=\beta$, these functions reduce to \eqref{eq:H-expectile} and \eqref{eq:L0} when $\Q=\P$.
Based on Proposition~\ref{pro:11}, we obtain the following lemma.

\begin{lemma}\label{lem:2}
Suppose that $\alpha\mathbb Q\ge (1-\alpha)\mathbb P$. Then  the policyholder's optimization
problem \eqref{eq:obj_general1} is equivalent to
\begin{equation}
\label{eq:obj_variational}
\inf_{d\in [0, \ex_\alpha^{\p,\Q}(X)]}\inf_{R\in\mathcal F}
\Bigl\{
H_1(d;R)\vee H_2(d;R)
\Bigr\}.
\end{equation}
That is, 
$f$  solves  \eqref{eq:obj_general1} if and only if  there exists a $d^* \in [0, \exd_\alpha(X)]$ such that $(d^*, R_f)$ solves \eqref{eq:obj_variational}.
\end{lemma}

Similar to solving the optimization problem \eqref{eq:obj_variationalR}, we solve the equivalent optimization problem \eqref{eq:obj_variational} in two steps. First, for a fixed $d\in [0, \exd_\alpha(X)]$, we solve the inner optimization problem with respect to the retention function $R$. Second, we optimize over $d$ to determine the optimal threshold $d^*$.

We first fix $d\in[0,\ex^{\mathbb P,\mathbb Q}_\alpha(X)]$ and solve the inner optimization problem  
\begin{equation}\label{eq:inner_problem}
\inf_{R\in\mathcal{F}}
\left\{
H_1(d;R)
\vee
H_2(d;R)
\right\}.
\end{equation}
To describe the optimal structure, we define the survival-ratio function by
\begin{equation}\label{HR}
r(t):=\frac{S_X^{\mathbb Q}(t)}{S_X^{\mathbb P}(t)}, \qquad t\in [0, M_\p).
\end{equation}
 The ratio in \eqref{HR} is well defined whenever $t \in [0, M_\p)$.  We note that $r(t)$ is not well defined for $t\in [M_\p, M_\Q)$ in the case $M_\Q> M_\p$, as $S_X^\p(t)=0$ and $S_X^\Q(t)>0$.

\begin{theorem}\label{thm2}
Suppose that $
\alpha \mathbb Q 
\ge
(1-\alpha)\mathbb P$, and define
\begin{equation}\label{eq:phi}
\psi(t)=-(1+\theta)+\frac{\alpha}{1-\alpha}r(t),\qquad t \in [0, M_\p).
\end{equation}
For each fixed $d\in[0,\exd_\alpha(X)]$, problem
\eqref{eq:inner_problem} admits an optimal retention of the form
$R_{k,c}(x)=\int_0^x R_{k,c}'(t)\d t$, where
\begin{equation}\label{eq:rkcq}
R_{k,c}'(t)=
\begin{cases}
1, &   t<d\wedge M_\P \ \text{or} \ (d\le t< M_\p,\,\psi(t)<k),\\[4pt]
\id_{\{t<c\}}, & d\le t< M_\p,\,\psi(t)=k,\\
0, & (d\le t<M_\p,\,\psi(t)>k)\ \text{or} \ t\ge  M_\p,
\end{cases}
\end{equation}
for some parameters $k,c\in[0,\infty]$. 
In particular, if $\Delta(d;R_{0,0})\ge0$, then $R_{0,0}$ is optimal for problem \eqref{eq:inner_problem}.
\end{theorem}

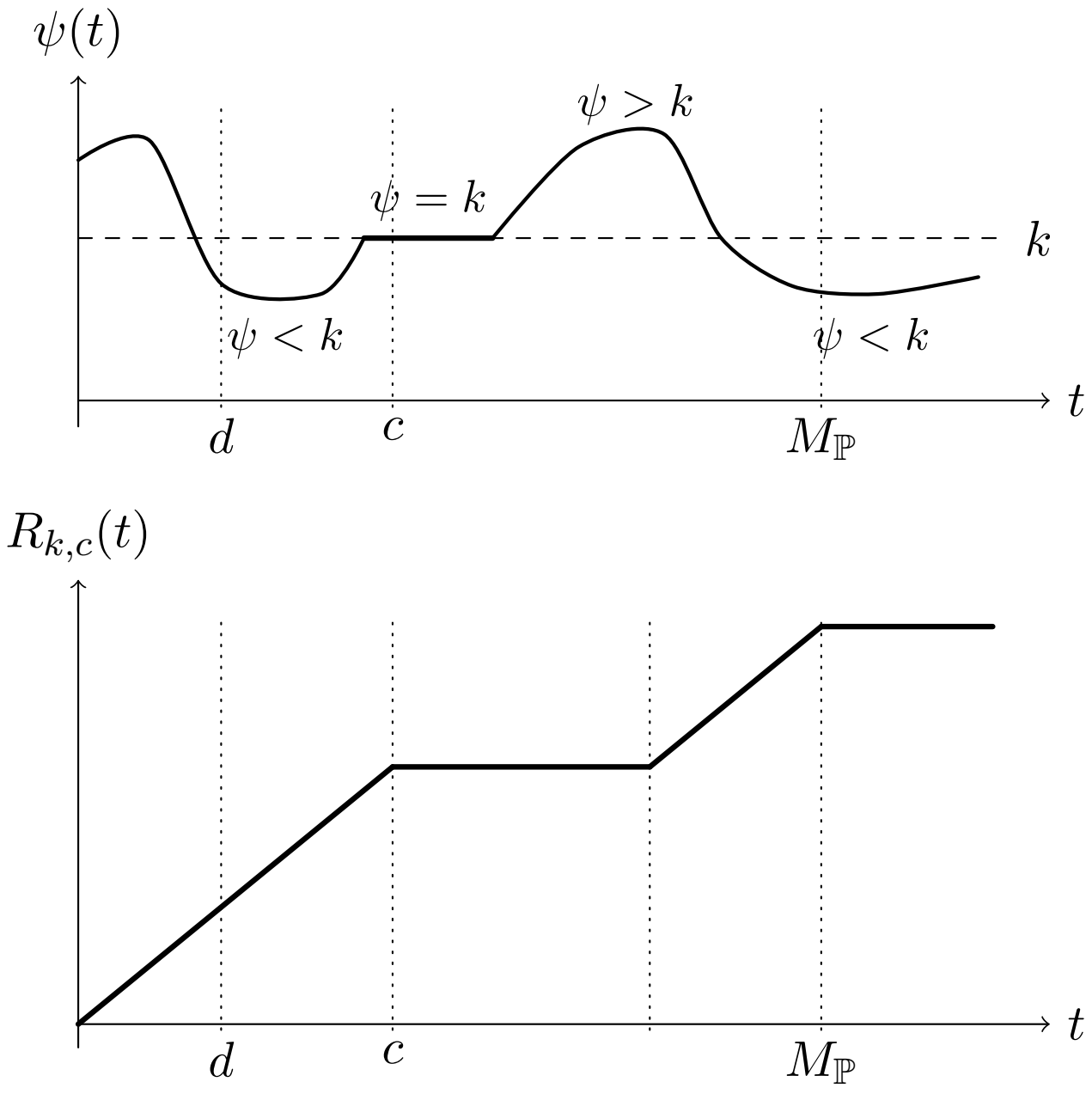
\begin{figure}[t]
\centering
\begin{tikzpicture}[line cap=round,line join=round]

\def\d{1.0}
\def\c{2.2}
\def\e{4.0}
\def\M{5.2}
\pgfmathsetmacro{\RM}{\c+(\M-\e)} 

\begin{scope}[shift={(0,4.8)},x=1.1cm,y=1.0cm]

\draw[->] (0,0) -- (6.8,0) node[right] {$t$};
\draw[->] (0,-0.2) -- (0,2.5) node[above] {$\psi(t)$};

\draw[dashed] (0,1.25) -- (6.5,1.25);
\node[right] at (6.5,1.25) {$k$};

\draw[dotted] (\d,-0.05) -- (\d,2.25);
\draw[dotted] (\c,-0.05) -- (\c,2.25);
\draw[dotted] (\M,-0.05) -- (\M,2.25);

\node[below] at (\d,0) {$d$};
\node[below] at (\c,0) {$c$};
\node[below] at (\M,0) {$M_{\mathbb P}$};

\draw[thick] plot[smooth] coordinates {
(0.0,1.85)
(0.5,2.00)
(1.0,0.90)
(1.7,0.82)
(2.0,1.25)
};

\draw[very thick] (2.0,1.25) -- (2.9,1.25);

\draw[thick] plot[smooth] coordinates {
(2.9,1.25)
(3.5,1.95)
(4.1,2.05)
(4.5,1.25)
(5.0,0.88)
(5.6,0.82)
(6.3,0.95)
};

\node at (1.45,0.48) {\small $\psi<k$};
\node[above] at (2.45,1.25) {\small $\psi=k$};
\node at (3.9,2.28) {\small $\psi>k$};
\node at (5.55,0.48) {\small $\psi<k$};

\end{scope}

\begin{scope}[shift={(0,0)},x=1.1cm,y=0.9cm]

\draw[->] (0,0) -- (6.8,0) node[right] {$t$};
\draw[->] (0,-0.2) -- (0,3.8) node[above] {$R_{k,c}(t)$};

\draw[dotted] (\d,-0.05) -- (\d,3.5);
\draw[dotted] (\c,-0.05) -- (\c,3.5);
\draw[dotted] (\e,-0.05) -- (\e,3.5);
\draw[dotted] (\M,-0.05) -- (\M,3.5);

\node[below] at (\d,0) {$d$};
\node[below] at (\c,0) {$c$};
\node[below] at (\M,0) {$M_{\mathbb P}$};

\draw[very thick] (0,0) -- (\c,\c);
\draw[very thick] (\c,\c) -- (\e,\c);
\draw[very thick] (\e,\c) -- (\M,\RM);
\draw[very thick] (\M,\RM) -- (6.4,\RM);

\end{scope}

\end{tikzpicture}
\caption{
Illustration of the threshold structure in Theorem~\ref{thm2}.
The marginal retention takes values $0$ or $1$ according to the
comparison between $\psi(t)$ and $k$.
}
\label{fig:threshold_indemnity1}
\end{figure}

Note that $R_{k,c}$ depends on $d$; we suppress this dependence in the notation. 
Figure~\ref{fig:threshold_indemnity1} illustrates the layerwise structure of the
optimal retention in Theorem~\ref{thm2}.
\begin{remark}
Theorem~\ref{thm2} provides a layerwise interpretation of the optimal
retention for each fixed $d$. All layers below $d\wedge M_\P$ are
fully retained, whereas those above $M_\P$ are fully ceded. Hence, when
$d<M_\P$, only the layers in $[d,M_\P)$ need to be determined.

For a layer $t\in[d,M_\P)$, increasing the marginal retention decreases
$H_2$, while its effect on $H_1$ is determined by $\psi(t)$. If
$\psi(t)<0$, both $H_1$ and $H_2$ decrease, so the layer is fully
retained. If $\psi(t)\ge0$, retaining the layer reduces $H_2$ at the
cost of increasing $H_1$, with relative cost $\psi(t)/(1+\theta)$.
Thus, layers with smaller values of $\psi(t)$ are more favorable to
retain. Accordingly, the optimal retention keeps layers in increasing
order of $\psi(t)$. There is a threshold $k$ such that layers with
$\psi(t)<k$ are fully retained, and those with $\psi(t)>k$ are fully
ceded.
\end{remark}

The following proposition gives a complete characterization of the optimal parameters $(k^*,c^*)$, as well as the outer optimal minimizer $d^*$.

\begin{proposition}\label{prop:4.3}
Suppose that $
\alpha \mathbb Q 
\ge
(1-\alpha)\mathbb P$. For each $d \in [0, \exd_\alpha(X\wedge M_\P)]$ such that $\Delta(d;R_{0,0})<0$, define
$
k^*(d)
=
\sup\{k\ge0:\Delta(d;R_{k,0})\le0\},
$
and choose $c^*(d)\in[0,\infty]$ such that
$
H_1\bigl(d;R_{k^*(d),c^*(d)}\bigr)
=
H_2\bigl(d;R_{k^*(d),c^*(d)}\bigr).$ 
Let
$$
V(d)
=
\begin{cases}
H_1(d;R_{0,0}),
& \text{if } \Delta(d;R_{0,0})\ge0,\\[4pt]
H_1\bigl(d;R_{k^*(d),c^*(d)}\bigr),
& \text{if } \Delta(d;R_{0,0})<0.
\end{cases}
$$
Then $V(d)$ is the optimal value of the inner problem \eqref{eq:inner_problem}, and the optimal parameter $d^*$ satisfies
$$
d^*
\in
\argmin_{d\in[0,\ex^{\mathbb P,\mathbb Q}_\alpha(X\wedge M_\P)]}
V(d).
$$
Moreover, an optimal solution to problem \eqref{eq:obj_variational} is
given by
$$
R^*=
\begin{cases}
R_{0,0},
& \text{if } \Delta(d^*;R_{0,0})\ge0,\\[4pt]
R_{k^*(d^*),c^*(d^*)},
& \text{if } \Delta(d^*;R_{0,0})<0,
\end{cases}
$$
where $R_{k,c}$ is defined in \eqref{eq:rkcq} with $d=d^*$.
\end{proposition}

Next, we consider two special cases in which $M_\p=M_\Q$ and 
the survival ratio $r$ in \eqref{HR}
is monotone. The function $r$ captures the tail probability ratio
between the two probability measures $\p$ and $\Q$. When $r$ is increasing, the measure
$\mathbb Q$ assigns increasingly larger relative weight to upper-tail
events than $\mathbb P$; hence $X$ has a heavier right tail under
$\mathbb Q$ in this relative sense. When $r$ is decreasing, $\mathbb Q$
assigns relatively less weight to upper-tail events than $\mathbb P$,
and thus the right tail is lighter under $\mathbb Q$ in the same sense.
Recall the retention functions $U_m$ and $W_{d,m}$ in \eqref{eq:UW}.

\begin{proposition}\label{prop:5}
Suppose that  $
\alpha \mathbb Q 
\ge
(1-\alpha)\mathbb P$, $M_\p=M_\Q$, and  $r$ is decreasing. Let $\psi$ be defined in \eqref{eq:phi} and
$
\widehat m=\inf\{t\in[0,M_\p): \psi(t)<0\}.$
If $\widehat m\le \ex^{\mathbb P,\mathbb Q}_\alpha(X)$, then an optimal retention function is
$
R^*=U_\infty,
$ that is, no insurance.
Otherwise, define
$$\widehat d=\inf\left\{d\in[0,\ex^{\mathbb P,\mathbb Q}_\alpha(X)]:
\Delta(d;W_{d,\widehat m})\le 0
\right\},$$
where
$$\Delta(d;W_{d,m})=\frac{\alpha}{1-\alpha}
\mathbb{E}^\Q\left[
(X-m)_+
\right]
-\mathbb{E}[(d-X)_+].$$
For each $d\in[\widehat d,\ex^{\mathbb P,\mathbb Q}_\alpha(X)]$, choose $m(d)\in[d,\widehat m]$ such that
$
\Delta(d;W_{d,m(d)})=0.
$
Then an optimal retention function is given by
$
R^*=W_{d^*,m(d^*)},
$
where
\begin{equation}\label{eq:d_star0}
d^*
\in
\argmin_{d\in[\widehat d,\ex_\alpha^{\P,\Q}(X)]}
\left\{
d-(1+\theta)
\left(
\E[X\wedge d]
+
\E[(X-m(d))_+]
\right)
\right\}.
\end{equation}
\end{proposition}

\begin{proposition}\label{prop:6}
Suppose that  $
\alpha \mathbb Q 
\ge
(1-\alpha)\mathbb P$, $M_\p=M_\Q$, and $r$ is increasing. Let $\psi$ be defined in \eqref{eq:phi},
$
\widehat m=\inf\{t\in[0,M_\p): \psi(t)\ge0\}$, and
$$\widehat d=
\inf\left\{
d\in[0,\ex_\alpha^{\mathbb P,\mathbb Q}(X)]:
\Delta(d;U_{\widehat m})\le0
\right\},$$
where
$$\Delta(d;U_m)=\frac{\alpha}{1-\alpha}\left(\E^\Q [X\wedge m]-\E^\Q[X\wedge d]\right)-\E[(d-X)_+]
$$
for $m\ge d$.
For each $d\in[\widehat d,\ex_\alpha^{\mathbb P,\mathbb Q}(X)]$, choose $m(d)\in[\widehat m\vee d,M_\p]$ such that
$
\Delta(d;U_{m(d)})=0.
$
Then an optimal retention function is given by
$
R^*=U_{m(d^*)},
$
where
\begin{equation}\label{eq:d_starm}
d^*
\in
\argmin_{d\in[\widehat d,\ex_\alpha^{\P,\Q}(X)]}
\left\{
d-(1+\theta)\E[X\wedge m(d)]
\right\}.
\end{equation}
\end{proposition}

Comparing Propositions~\ref{prop:5} and
\ref{prop:6}, we  see that when $r$ is decreasing, the optimal
contract is either  no insurance   or  a limited stop-loss contract 
with indemnity 
$
f(X)
=
(X-d^*)_+-(X-m^*)_+ ,
$ where $m^*=m(d^*)$.
Thus, only the loss layer between $d^*$ and $m^*$ is transferred, while
losses above $m^*$ generate no additional indemnity. This occurs because
$\mathbb Q$ assigns relatively less weight to extreme losses than
 $\mathbb P$. In contrast, when $r$ is increasing, $\mathbb Q$ assigns
relatively more weight to extreme losses, and the
optimal contract is the standard stop-loss indemnity
$
f(X)=(X-m^*)_+,
$
under which all losses above  $m^*$ are 
transferred.

\begin{remark}
Both Propositions~\ref{prop:5} and~\ref{prop:6} reduce to the classical expectile case when $\mathbb P=\mathbb Q$.  We illustrate this
reduction using Proposition~\ref{prop:6}. In this case, $r(t)=1$ for
all $t\ge0$, and hence
\[
\psi(t)
=
-(1+\theta)+\frac{\alpha}{1-\alpha}
=
\beta-\theta.
\]
If $\theta\ge\beta$, then $\psi(t)\le0$, and no insurance is optimal,
as established in Theorem~\ref{thm1}. If $\theta<\beta$, then
$\psi(t)>0$ for all $t\ge0$, so that $\widehat m=0$ and $\widehat d=0$ in
Proposition~\ref{prop:6}. For each $d$, the threshold
$m(d)$ is determined by
$\Delta(d;U_{m(d)})=0,
$
which is equivalent to
\[
(1+\beta)\E[X\wedge m(d)]
=
d+\beta\E[X\wedge d].
\]
This is precisely the threshold relation in \eqref{eq:m_star}.
Moreover, the outer minimization in Proposition~\ref{prop:6} reduces
to \eqref{eq:d_star}. Thus, Proposition~\ref{prop:6} recovers
Theorem~\ref{thm1}.
\end{remark}

\section{Heterogeneous beliefs in premium pricing}
\label{sec:5}

We now consider a distinct source of belief heterogeneity arising through premium pricing. The policyholder evaluates the retained loss using an expectile  under the subjective probability measure $\mathbb P$, whereas the insurer prices the ceded loss under a possibly different probability measure $\mathbb Q$. Both parties are assumed to be aware of each other's beliefs.

Under heterogeneous beliefs, for $X\in\mathcal X$, the terminal loss takes the same form as in Section~\ref{sec:3},
\[
T_f(X)=X-f(X)+\Pi^{\mathbb Q}(f(X)),
\]
except that the premium is now evaluated under $\mathbb Q$. 
Using the expected-value premium principle,
\[
\Pi^{\mathbb Q}(f(X))=(1+\theta)\mathbb E^{\mathbb Q}[f(X)].
\]
The corresponding policyholder's problem is
\begin{equation}
\label{eq:obj-premium-heterogeneity}
\inf_{f\in\mathcal F}
\ex_\alpha\bigl(T_f(X)\bigr).
\end{equation}
We keep the notation $H_1$ and $H_2$ of Section \ref{sec:3} for their counterparts under heterogeneous premium beliefs. For $d\ge0$ and $R\in\mathcal F$, let
\begin{align}
H_1(d;R)
&=
\mathbb E[R(X)]
-(1+\theta)\mathbb E^{\mathbb Q}[R(X)]
+\beta\,\mathbb E[(R(X)-d)_+],
\label{eq:H1-premium}
\\
H_2(d;R)
&=
d-(1+\theta)\mathbb E^{\mathbb Q}[R(X)].
\label{eq:H2-premium}
\end{align}
When $\Q=\P$, we have $H_1(d;R)=-\theta\,\E[R(X)]+\beta\,\E[(R(X)-d)_+]$ and $H_2(d;R)=d-(1+\theta)\E[R(X)]$. These coincide with \eqref{eq:H-expectile} with $\Q=\P$. Note that $\Q$ plays different roles in the two sections: in Section~\ref{sec:4} it evaluates the upper deviation, whereas here it is the pricing measure. Moreover, $H_1(d;R)-H_2(d;R)=\E[R(X)]+\beta\E[(R(X)-d)_+]-d=\Delta(d;R)$, where $\Delta$ is given by \eqref{eq:L0}; it does not involve $\Q$.
The proof of the following lemma is analogous to that of Lemma \ref{lem1}, and therefore is omitted.

\begin{lemma}
\label{lem3}
Let $\alpha\in(1/2,1)$. Then  the policyholder's optimization problem
\eqref{eq:obj-premium-heterogeneity} is equivalent to
\begin{equation}
\label{eq:obj_variational2}
\inf_{d\ge 0}\inf_{R\in\mathcal F}
\Bigl\{
H_1(d;R)\vee H_2(d;R)
\Bigr\}.
\end{equation}
\end{lemma}
The heterogeneity of beliefs under the premium principle makes the optimization problem in \eqref{eq:obj_variational2} more involved than that in \eqref{eq:obj_variational}, because both $H_1$ and $H_2$ depend on expectations under $\mathbb Q$.
We first show that we can replace $d$ with $R(d_0)$ in the problem \eqref{eq:obj_variational2}, which will help in finding the optimal form of the retention function.

\begin{lemma}\label{lem:4}
Let $\alpha\in(1/2,1)$. For $d_0\ge0$ and $R\in\mathcal F$, let $G_i(d_0;R):=H_i(R(d_0);R)$, $i=1,2$. Then
\begin{equation*}
\inf_{d_0\geq0}\inf_{R\in\mathcal F}
\bigl\{
G_1(d_0;R)\vee G_2(d_0;R)
\bigr\}=\inf_{d \geq0}\inf_{R\in\mathcal F}
\Bigl\{
H_1(d;R)\vee H_2(d;R)
\Bigr\}.
\end{equation*}
\end{lemma}

Hence, instead of solving problem \eqref{eq:obj_variational2}, we focus on
\begin{equation}\label{eq:obj_variational3}
\inf_{d_0\geq0}\inf_{R\in\mathcal F}
\bigl\{
G_1(d_0;R)\vee G_2(d_0;R)
\bigr\}.
\end{equation}
In the following theorem, we provide a structure of the optimal retention function $R$ for a fixed $d_0$.

\begin{theorem}\label{thm:5.1}
Suppose that  $M:=M_{\mathbb P}=M_{\mathbb Q}$. For any given $d_0\in[0,M]$, an optimal solution to the inner problem of \eqref{eq:obj_variational3} is given by $R_{k_1,c_1,k_2,c_2}(x)=\int_0^x R'_{k_1,c_1,k_2,c_2}(t)\d t$, where
\[
R'_{k_1,c_1, k_2, c_2}(t)=
\begin{cases}
1, 
& 1-(1+\theta)S_X^\Q(t)<k_1\big((1+\theta)S_X^\Q(t)-S_X^\P(t)\big),\\
\id_{\{t\le c_1\}}, 
& 1-(1+\theta)S_X^\Q(t)=k_1\big((1+\theta)S_X^\Q(t)-S_X^\P(t)\big),\\
0, 
& 1-(1+\theta)S_X^\Q(t)>k_1\big((1+\theta)S_X^\Q(t)-S_X^\P(t)\big),
\end{cases}
\]
for $0\leq t<d_0$,
and
\[
R'_{k_1, c_1, k_2,c_2}(t)=
\begin{cases}
1, 
& (1+\beta)S_X^\P(t)-(1+\theta)S_X^\Q(t)<k_2(1+\theta)S_X^\Q(t),\\
\id_{\{t\le c_2\}}, 
& (1+\beta)S_X^\P(t)-(1+\theta)S_X^\Q(t)=k_2(1+\theta)S_X^\Q(t),\\
0, 
& (1+\beta)S_X^\P(t)-(1+\theta)S_X^\Q(t)>k_2(1+\theta)S_X^\Q(t),
\end{cases}
\]
for $t\ge d_0$, where  $k_i,c_i \in [0, \infty]$ for $i\in \{1,2\}$.
\end{theorem}

\begin{figure}[t]
\centering
\begin{tikzpicture}[line cap=round,line join=round,>=latex]

\def\cOne{3.15}
\def\dZero{5.00}
\def\cTwo{7.10}
\def\xmax{10.0}

\def\kone{1.16}
\def\ktwo{0.98}

\def\aOne{2.65}
\def\bOne{3.80}
\def\aTwo{6.45}
\def\bTwo{7.70}
\def\xTwo{8.95}

\begin{scope}[shift={(0,5.5)},x=1.08cm,y=1.0cm]

\draw[->] (0,0) -- (\xmax,0) node[right] {$t$};
\draw[->] (0,-0.15) -- (0,2.1) node[above] {$\xi_i(t)$};

\draw[dashed] (0,\kone) -- (\dZero-0.12,\kone);
\node[left] at (0,\kone) {$k_1$};

\draw[dashed] (\dZero+0.15,\ktwo) -- (\xmax-0.08,\ktwo);
\node[right] at (\xmax-0.03,\ktwo) {$k_2$};

\draw[densely dashed] (\dZero,-0.03) -- (\dZero,2.0);

\foreach \x/\lab in {
\cOne/{c_1},
\dZero/{d_0},
\cTwo/{c_2}
}{
  \draw[dotted] (\x,-0.02) -- (\x,1.92);
  \node[below] at (\x,0) {$\lab$};
}

\draw[thick]
plot[smooth] coordinates {
(0.15,0.72)
(0.75,0.92)
(1.55,\kone)
(2.10,1.46)
(\aOne,\kone)
};

\draw[very thick] (\aOne,\kone) -- (\bOne,\kone);

\draw[thick]
plot[smooth] coordinates {
(\bOne,\kone)
(4.15,1.30)
(4.55,1.60)
(4.85,1.76)
};

\node at (0.85,0.58) {\scriptsize $\xi_1<k_1$};
\node at (2.00,1.78) {\scriptsize $\xi_1>k_1$};
\node at (3.20,0.75) {\scriptsize $\xi_1=k_1$};

\draw[thick]
plot[smooth] coordinates {
(\dZero+0.18,1.44)
(5.78,1.30)
(\aTwo,\ktwo)
};

\draw[very thick] (\aTwo,\ktwo) -- (\bTwo,\ktwo);

\draw[thick]
plot[smooth] coordinates {
(\bTwo,\ktwo)
(8.05,0.68)
(8.42,0.72)
(\xTwo,\ktwo)
(9.35,1.34)
(9.75,1.52)
};

\node at (5.85,1.78) {\scriptsize $\xi_2>k_2$};
\node at (7.08,0.75) {\scriptsize $\xi_2=k_2$};
\node at (8.28,0.28) {\scriptsize $\xi_2<k_2$};

\node[align=center] at (2.35,-0.8)
{\scriptsize
$\displaystyle
\xi_1(t)
=
\frac{1-(1+\theta)S_X^\Q(t)}
     {(1+\theta)S_X^\Q(t)-S_X^\P(t)}
$};

\node[align=center] at (7.55,-0.8)
{\scriptsize
$\displaystyle
\xi_2(t)
=
\frac{(1+\beta)S_X^\P(t)-(1+\theta)S_X^\Q(t)}
     {(1+\theta)S_X^\Q(t)}
$};

\end{scope}

\begin{scope}[shift={(0,0)},x=1.08cm,y=0.72cm]

\draw[->] (0,0) -- (\xmax,0) node[right] {$t$};
\draw[->] (0,-0.15) -- (0,4.95)
node[above] {$R_{k_1,c_1,k_2,c_2}(t)$};

\draw[densely dashed] (\dZero,-0.02) -- (\dZero,4.75);

\foreach \x/\lab in {
\cOne/{c_1},
\dZero/{d_0},
\cTwo/{c_2}
}{
  \draw[dotted] (\x,-0.02) -- (\x,4.55);
  \node[below] at (\x,0) {$\lab$};
}

\def\Rone{1.55}
\def\Rtwo{1.55}
\def\Rthree{2.05}
\def\Rfour{2.05}
\def\Rfive{2.70}
\def\Rsix{4.20}

\draw[very thick]
(0,0)
-- (1.55,\Rone)
-- (\aOne,\Rtwo)
-- (\cOne,\Rthree)
-- (\dZero,\Rfour)
-- (\aTwo,\Rfour)
-- (\cTwo,\Rfive)
-- (\bTwo,\Rfive)
-- (\xTwo,\Rsix)
-- (9.75,\Rsix);

\end{scope}

\end{tikzpicture}

\caption{
Illustration of the threshold structure in Theorem~\ref{thm:5.1}. The marginal retention takes values $0$ or $1$ according to the corresponding threshold rules, where $\xi_1$ and $\xi_2$ are given in \eqref{eq:xi} and are defined whenever their denominators are positive.
}
\label{fig:threshold_indemnity_twostage}
\end{figure}
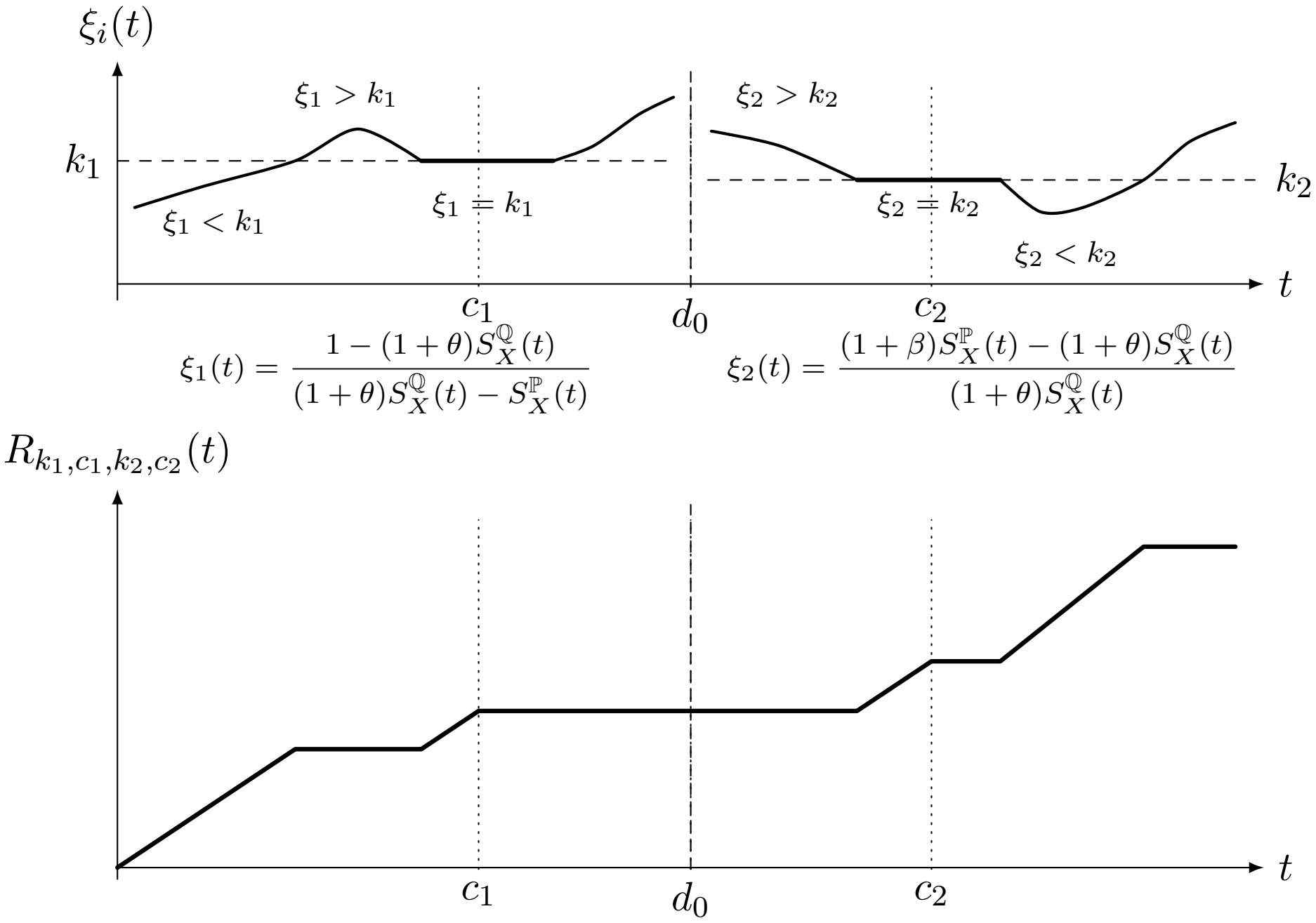

The retention $R_{k_1,c_1,k_2,c_2}$ depends on $d_0$, and we suppress this dependence in the notation; in $G_i(d_0;R_{k_1,c_1,k_2,c_2})$, the retention is always constructed with the same $d_0$.
Figure~\ref{fig:threshold_indemnity_twostage} illustrates the marginal-layer structure of the optimal retention in Theorem~\ref{thm:5.1}, where
\begin{equation}\label{eq:xi}
\xi_1(t)
=
\frac{1-(1+\theta)S_X^\Q(t)}
     {(1+\theta)S_X^\Q(t)-S_X^\P(t)},
     \qquad
\xi_2(t)
=
\frac{(1+\beta)S_X^\P(t)-(1+\theta)S_X^\Q(t)}
     {(1+\theta)S_X^\Q(t)}.
\end{equation}
Whenever the denominators are positive, the marginal retention equals $1$ if $\xi_1(t)<k_1$ for $t<d_0$, and if $\xi_2(t)<k_2$ for $t\ge d_0$.

\begin{remark}
The assumption $M_{\mathbb P}=M_{\mathbb Q}$ in
Theorem~\ref{thm:5.1} is made only to simplify the presentation.
When the two essential suprema differ, the behavior of an optimal
retention outside their common support can be characterized directly.

If $M_{\mathbb P}<M_{\mathbb Q}$, for any $R\in\mathcal F$, define
$
\overline R(x)
=
R(x\wedge M_{\mathbb P})
+
(x-M_{\mathbb P})_+.
$
 It is clear that 
$\overline R\in\mathcal F$, $\overline R(x)\ge R(x)$ for $x>M_{\mathbb P}$, and 
$\overline R(X)=R(X)$ $\mathbb P$-a.s. because
$\mathbb P(X>M_{\mathbb P})=0$. Hence, the expectations of $\overline R(X)$ and $R(X)$ under $\P$ coincide,
while
$
\E^\Q[\overline R(X)]\ge\E^\Q[R(X)].
$
Therefore,
$
H_i(d;\overline R)\le H_i(d;R)
$ for $i=1,2$.
Thus $\overline R$ dominates $R$. In particular, an optimal retention
can be chosen such that
$
R'(t)=1$ for any $t>M_{\P}.
$
That is, all loss layers above $M_{\P}$ are fully retained. Intuitively,
these layers do not affect the policyholder's risk evaluation under
$\P$, whereas ceding them may still increase the premium evaluated
under $\Q$. 

If $M_{\mathbb P}>M_{\mathbb Q}$, for any $R\in\mathcal F$, define
$
\overline R(x)
=
R(x\wedge M_{\mathbb Q}).
$
Then we have  $\overline R\in\mathcal F$, $\overline R(x)\le R(x)$ for
$x>M_{\mathbb Q}$, and
$\overline R(X)=R(X)$ $\mathbb Q$-a.s. because
$\mathbb Q(X>M_{\mathbb Q})=0$. Hence
$\E^\Q[\overline R(X)]=\E^\Q[R(X)]$, while
$\E[\overline R(X)]\le\E[R(X)]$ and
$\E[(\overline R(X)-d)_+]\le
\E[(R(X)-d)_+]$. Therefore,
$H_1(d;\overline R)\le H_1(d;R)$ and
$H_2(d;\overline R)=H_2(d;R)$.
Thus $\overline R$ dominates $R$, and an optimal retention can be
chosen such that $R'(t)=0$ a.e.\ for $t>M_{\mathbb Q}$. That is, all
loss layers above $M_{\mathbb Q}$ are fully ceded. These layers affect
the policyholder's risk under $\mathbb P$ but do not increase the
premium evaluated under $\mathbb Q$.
\end{remark}

The following proposition provides a full characterization of the optimal solutions $(k_i^*,c_i^*)$ for $i=1,2$, as well as the outer optimal  $d_0^*$. 

\begin{proposition}\label{prop:5.1}
Suppose that $M:=M_\P=M_\Q$. Define
\[
d_1
=
\sup\left\{
d_0\in[0,M]:
G_1(d_0;R_{\infty,0,0,0})
>
G_2(d_0;R_{\infty,0,0,0})
\right\}
\]
and
\[
d_2
=
\inf\left\{
d_0\in[0,M]:
G_1(d_0;R_{0,0,\infty,0})
<
G_2(d_0;R_{0,0,\infty,0})
\right\}.
\]
We have $d_1\le d_2$.
For each $d_0\in[d_1,d_2]$, define
\[
k^*(d_0)
=
\inf\left\{
k\ge0:
G_1(d_0;R_{k,0,1/k,0})
\le
G_2(d_0;R_{k,0,1/k,0})
\right\}.
\]
Choose $c_1^*(d_0),c_2^*(d_0)\in[0,\infty]$ such that
\[
G_1\bigl(
d_0;
R_{k^*(d_0),c_1^*(d_0),1/k^*(d_0),c_2^*(d_0)}
\bigr)
=
G_2\bigl(
d_0;
R_{k^*(d_0),c_1^*(d_0),1/k^*(d_0),c_2^*(d_0)}
\bigr).
\]
Then an optimal solution is
$
R^*
=
R_{k^*(d_0^*),c_1^*(d_0^*),
1/k^*(d_0^*),c_2^*(d_0^*)}
$ (constructed with $d_0=d_0^*$),
where
\[
d_0^*
\in
\argmin_{d_0\in[d_1,d_2]}
G_1\bigl(
d_0;
R_{k^*(d_0),c_1^*(d_0),
1/k^*(d_0),c_2^*(d_0)}
\bigr).
\]
\end{proposition}

\begin{remark}
We note that the range of $d_0$ in Proposition~\ref{prop:5.1} is
$[0,M]$ and, unlike the range of $d$ in Lemma~\ref{lem1},
it cannot in general be directly restricted to
$[0,\ex_\alpha(X)]$. The threshold $d_2$ in
Proposition~\ref{prop:5.1} satisfies
$
d_2\ge \ex_\alpha(X).
$
Indeed, for every $d_0\le \ex_\alpha(X)$,
\[
\begin{aligned}
G_1\bigl(d_0;R_{0,0,\infty,0}\bigr)
-
G_2\bigl(d_0;R_{0,0,\infty,0}\bigr)
&\ge
\int_0^{d_0}\bigl(S_X^\P(t)-1\bigr)\,\d t
+
\int_{d_0}^{M}(1+\beta)S_X^\P(t)\,\d t\\
&=
\E[X]+\beta\E[(X-d_0)_+]-d_0
\ge0,
\end{aligned}
\]
where the last inequality follows from $d_0\le\ex_\alpha(X)$ and \eqref{ex:rep}.
Hence no $d_0<\ex_\alpha(X)$ can satisfy the defining inequality
for $d_2$. Thus Proposition~\ref{prop:5.1} does not in general
reduce the outer search interval to $[0,\ex_\alpha(X)]$.
\end{remark}

In the following, suppose that the distribution of $X$ under $\mathbb Q$ is
related to that under $\mathbb P$ through the survival distortion
$F_X^{\mathbb Q}(x)=1-g(S_X^{\mathbb P}(x))$, where
$g:[0,1]\to[0,1]$ is an increasing distortion function satisfying
$g(0)=0$ and $g(1)=1$. Then the expected-value premium principle
under $\mathbb Q$ can be written as
\begin{equation}\label{eq:distortion_pre}
\Pi^{\mathbb Q}(f(X))
=
(1+\theta)\E^{\mathbb Q}[f(X)]
=
(1+\theta)\int_0^{M_{\mathbb Q}}
g\!\left(S_{f(X)}^{\mathbb P}(x)\right)\,\mathrm dx .
\end{equation}
Thus, the premium can be viewed as a distortion premium with an
additional safety loading. When $\theta=0$, it reduces to the standard
distortion premium principle.

We next derive explicit forms of the optimal retention under two
representative classes of distortion functions. When $g$ is concave,
small survival probabilities receive relatively larger weights, making
upper-tail losses comparatively more expensive to insure, whereas a
convex $g$ generates the opposite weighting pattern. For a retention
function $R(x)=\int_0^x q(t)\,\mathrm dt$ with $0\le q(t)\le1$, the
marginal representation gives
$
(1+\theta)\E^{\mathbb Q}[R(X)]
=
(1+\theta)\int_0^{M_{\mathbb Q}}
q(t)g(S_X^{\mathbb P}(t))\,\mathrm dt.
$
A key marginal index used in the subsequent analysis is
$$\kappa(t):=(1+\theta)g(S_X^{\mathbb P}(t))
-(1+\beta)S_X^{\mathbb P}(t),$$which determines the explicit
structure of the optimal retention below.

Suppose first that $g$ is concave. Since $g(0)=0$ and $g(1)=1$,
concavity implies $g(u)\ge u$ for all $u\in[0,1]$ and that
$u\mapsto g(u)/u$ is decreasing on $(0,1)$. Moreover,
$S_X^\Q(x)=g(S_X^\P(x))$. Hence $S_X^\Q(x)>0$ if and only if
$S_X^\P(x)>0$, and therefore $M_\Q=M_\P=:M$. Recall $U_m$ and $W_{d,m}$ in \eqref{eq:UW}.

\begin{proposition}\label{prop:concave-distortion}
Suppose that $g:[0,1]\to[0,1]$ is a concave distortion function and $M=M_\p=M_\Q$.
\begin{enumerate}[(i)]
\item 
If
$
\kappa\bigl(\ex_\alpha(X)\bigr)\geq0,$
then no insurance is optimal; that is,
$
R^*=U_\infty.
$

\item 
If
$
\kappa\bigl(\ex_\alpha(X)\bigr)<0,
$
define
$$
\widehat m
=
\inf\left\{
m\in[\ex_\alpha(X),M]:
\kappa(m)\geq0
\right\}
$$
and
$$
\widehat d
=
\inf\left\{
d\in[0,\ex_\alpha(X)]:
H_1(d;W_{d,\widehat m})
\leq
H_2(d;W_{d,\widehat m})
\right\}.
$$
For each $d\in[\widehat d,\ex_\alpha(X)]$, define
\[
m(d)
=
\inf\left\{
m\in[\ex_\alpha(X),\widehat m]:
H_1(d;W_{d,m})
\leq
H_2(d;W_{d,m})
\right\}.
\]
An optimal solution to \eqref{eq:obj_variational2} is $R^*=W_{d^*,m(d^*)},$
where
$$d^*\in \argmin_{[\widehat d,\ex_\alpha(X)]} H_2(d;W_{d, m(d)}).$$
\end{enumerate}
\end{proposition}

Note that, when $\theta=0$, the optimal solution coincides with that in
Example~4.2 of \cite{CW16} under the Wang premium principle. Moreover, our
characterization sharpens this result by showing that the optimal $d$ only
needs to be searched over the reduced interval
$
  [\widehat d,\ex_\alpha(X)].
$

We next turn to the convex case, where the monotonicity of $g(u)/u$ is reversed. As a result, the optimal contract is no longer a two-layer retention, but a pure upper-limit retention. Unlike in the concave case, convexity alone does not guarantee equality of the two essential suprema, so the common-support condition is imposed explicitly below.

\begin{proposition}\label{prop:5.3}
Suppose that $g:[0,1]\to[0,1]$ is a convex distortion function and that $M_\P=M_\Q=:M$.
Define
\[
\widehat m
=
\inf\left\{
m\in[0,M):
\kappa(m)<0
\right\}
\quad\text{and}\quad
\widehat d
=
\inf\left\{
d\in[0,\ex_\alpha(X)]:
H_1(d;U_{\widehat m})
\leq
H_2(d;U_{\widehat m})
\right\}.
\]
For each $d\in[\widehat d,\ex_\alpha(X)]$, define
\[
m(d)
=
\inf\left\{
m\in[\widehat m\vee d,M]:
H_1(d;U_m)
\geq
H_2(d;U_m)
\right\}.
\]
Then an optimal solution to problem
\eqref{eq:obj_variational2} is given by
$
R^*
=
U_{m(d^*)}$,
where
$$
d^*
=
\inf\left(
\left\{
d\in[\widehat d,\ex_\alpha(X)):
\left(H_2(d;U_{m(d)})\right)'_+\ge0
\right\}
\cup\{\ex_\alpha(X)\}
\right).
$$
\end{proposition}

The distortion function $g$ determines the relative premium weight assigned to different loss layers. By Propositions~\ref{prop:concave-distortion} and~\ref{prop:5.3}, when $g$ is concave, the relative weight $g(S_X^\P(t))/S_X^\P(t)$ increases with the loss level $t$, making upper-tail losses relatively more expensive to insure. The policyholder therefore retains the highest layers and purchases insurance mainly for an intermediate layer, leading to the optimal retention
$
R^*(X)=X\wedge d^*+(X-m(d^*))_+.
$
Equivalently, the indemnity is concentrated on the intermediate layer $(d^*,m(d^*))$. In contrast, when $g$ is convex, $g(S_X^\P(t))/S_X^\P(t)$ decreases with $t$, so upper-tail losses are relatively less costly to insure. The policyholder then transfers the upper tail while retaining lower layers, resulting in
$
R^*(X)=X\wedge m(d^*).
$

\begin{remark}\label{rem:5.2}
The framework can also accommodate belief heterogeneity in both risk
evaluation and premium pricing. Suppose that the lower and upper partial
deviations are evaluated under $\P$ and $\Q_1$, respectively, while the
ceded loss is priced under $\Q_2$. If
$\alpha\Q_1\ge(1-\alpha)\P$, then, up to an additive constant, the
problem again reduces to
\[
\inf_{d\ge0}\inf_{R\in\mathcal F}
\{H_1(d;R)\vee H_2(d;R)\},
\]
where $H_1$ is now given by
\[
H_1(d;R)
=
\E^\P[R(X)]
-(1+\theta)\E^{\Q_2}[R(X)]
-\E^\P[(R(X)-d)_+]
+\frac{\alpha}{1-\alpha}\E^{\Q_1}[(R(X)-d)_+],
\]
and $H_2(d;R)=d-(1+\theta)\E^{\Q_2}[R(X)]$. 
In general, the interaction between $\Q_1$ and $\Q_2$ makes the
marginal comparison more involved and requires further analysis. A simple
contract structure can nevertheless be obtained when
$S_X^{\Q_2}(t)=g(S_X^\P(t))$ and
$r(t)=S_X^{\Q_1}(t)/S_X^\P(t)$ is monotone. Under a common-support
condition, if $g$ is concave and $r$ is decreasing, it is straightforward
to verify that the argument in Proposition~\ref{prop:concave-distortion}
applies directly and yields a two-layer retention. Similarly, if $g$ is
convex and $r$ is increasing, the argument in Proposition~\ref{prop:5.3}
applies directly and yields an upper-limit retention.
\end{remark}

\section{Numerical illustrations}
\label{sec:6}

In this section, we use numerical examples to illustrate the optimal contract structures characterized above and their sensitivity to the model parameters. We consider separately belief heterogeneity in the duet expectile objective and in premium pricing under distortion principles.

\subsection{Belief heterogeneity under a duet expectile}
\label{sec:6.1}

The global dominance condition in Lemma~\ref{lem:2} can be restrictive. Under the weaker local tail dominance condition below, optimal indemnities can still be recovered from optimal pairs of the two-step problem that satisfy the duet-expectile balance equation.

\begin{proposition}\label{prop:local-dominance}
Suppose that $\P$ and $\Q$ are not mutually singular, $M_{\P}=M_{\Q}$, and
$\alpha\Q(X>t)\ge(1-\alpha)\P(X>t)$ for $0\le t\le\exd_\alpha(X)$.
Then $f$ solves \eqref{eq:obj_general1} if and only if there exists
$d^*\in[0,\exd_\alpha(X)]$ such that $(d^*,R_f)$ solves
\eqref{eq:obj_variational} and $\Delta(d^*;R_f)=0$.
\end{proposition}

We  next consider a special form of belief heterogeneity in which the loss is exponentially distributed under both $\P$ and $\Q$, but with different rate parameters. Specifically, $S_X^\P(t)=e^{-\lambda_\P t}$ and $S_X^\Q(t)=e^{-\lambda_\Q t}$ for $t\ge0$. Hence $M_\P=M_\Q=\infty$ and  $r(t)=e^{-(\lambda_\Q-\lambda_\P)t}$. The case $\lambda_\Q=\lambda_\P$ corresponds to homogeneous beliefs. If $\lambda_\Q<\lambda_\P$, the loss has a heavier tail under $\Q$, whereas $\lambda_\Q>\lambda_\P$ corresponds to a lighter tail under $\Q$. In the latter case, the global dominance condition $\alpha\Q\ge(1-\alpha)\P$ may fail. Indeed, this condition implies $r(t)\ge(1-\alpha)/\alpha$ for every $t\ge0$, whereas $r(t)\to0$ as $t\to\infty$ whenever $\lambda_\Q>\lambda_\P$.

We set $\alpha=0.9$, $\theta=0.4$, and $\lambda_\P=1$, and consider $\lambda_\Q\in\{0.5,1,1.2\}$. The local tail dominance condition reduces to $r(t)\ge(1-\alpha)/\alpha=1/9$ for $0\le t\le\ex_\alpha^{\P,\Q}(X)$. For $\lambda_\Q\le\lambda_\P$, we have $r(t)\ge1$, so the condition holds automatically. For $\lambda_\Q=1.2$, $r(t)=e^{-0.2t}$ is decreasing, and it is therefore sufficient to check the condition at $t=\ex_\alpha^{\P,\Q}(X)$. In this case, $\ex_\alpha^{\P,\Q}(X)=1.7472$ and $r(\ex_\alpha^{\P,\Q}(X))=0.7051>1/9$, so the local condition is satisfied. Thus, Proposition~\ref{prop:local-dominance} applies to all three cases, including $\lambda_\Q=1.2$, for which the global dominance condition fails.

\begin{figure}[t]
\centering
\includegraphics[width=0.6\linewidth]{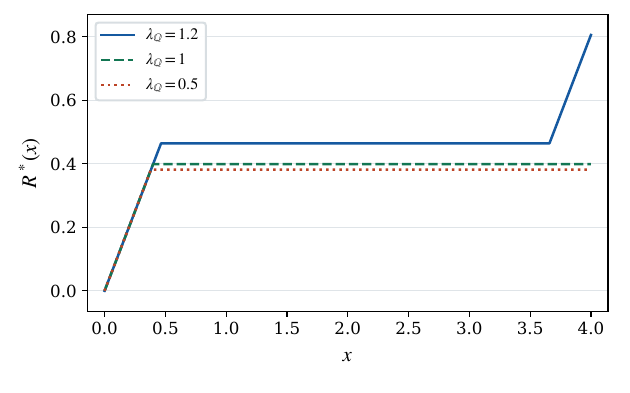}
\caption{Effects of the relationship between $\lambda_\P$ and $\lambda_\Q$
on the  retained-loss function.}
\label{fig:thm61-numerical}
\end{figure}

Figure~\ref{fig:thm61-numerical} illustrates how belief heterogeneity
affects the optimal allocation of loss layers. When $\lambda_{\Q}=1$
and $\lambda_{\Q}=0.5$, the optimal retained-loss function is
$R^*(X)=X\wedge d$, with $d=0.40$ and $d=0.38$, respectively.
Equivalently, the optimal indemnity is the stop-loss contract
$f^*(X)=(X-d)_+$. In particular, when
$\lambda_{\Q}=0.5<\lambda_{\P}$, the loss has a heavier tail under
$\Q$ and $r(t)=S_X^\Q(t)/S_X^\P(t)$ is increasing. Thus, $\Q$
assigns progressively greater relative weight to higher loss layers
than $\P$. Since the upper deviation in the duet expectile is evaluated
under $\Q$, these layers become more important in the risk evaluation
and are therefore more attractive to transfer. Accordingly, the
deductible decreases from $0.40$ under homogeneous beliefs to $0.38$,
corresponding to greater insurance coverage.

When $\lambda_{\Q}=1.2>\lambda_{\P}$, the optimal retained-loss
function becomes $R^*(X)=X\wedge d+(X-m)_+$, with $d=0.46$ and
$m=3.66$. The corresponding indemnity is
$f^*(X)=(X-d)_+-(X-m)_+$, so insurance covers only the intermediate
loss layer $(d,m]$. In this case, the loss has a lighter tail under
$\Q$ and $r(t)$ is decreasing. Hence, the relative weight assigned
by $\Q$ decreases with the loss level, making sufficiently high loss
layers more attractive to retain rather than transfer.

\begin{figure}[t]
\centering
\begin{subfigure}{0.495\linewidth}
    \centering
    \includegraphics[width=0.95\linewidth]{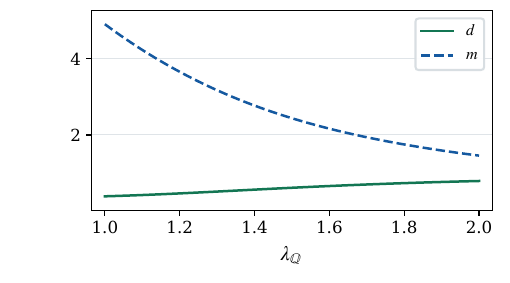}
    \caption{$\lambda_\Q>\lambda_\P$}
    \label{fig4:sub1}
\end{subfigure}
\hfill
\begin{subfigure}{0.495\linewidth}
    \centering
    \includegraphics[width=0.95\linewidth]{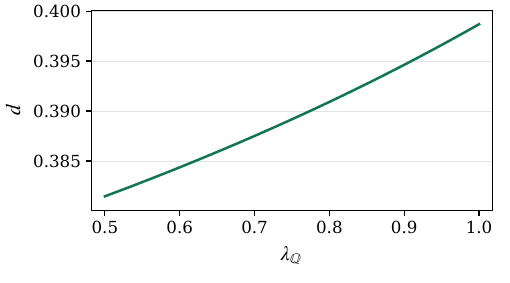}
    \caption{$\lambda_\Q<\lambda_\P$}
    \label{fig4:sub2}
\end{subfigure}
\caption{Effects of $\lambda_\Q$ on the parameters of the retained-loss function.}
\label{fig:thm61-lambdaQ}
\end{figure}

Figure~\ref{fig:thm61-lambdaQ} further illustrates the effects of
$\lambda_{\Q}$ on the optimal contract parameters. In the left panel,
where $\lambda_{\Q}>\lambda_{\P}$, increasing $\lambda_{\Q}$ from
$1.0$ to $2.0$ makes the tail under $\Q$ lighter. The deductible $d$
increases from $0.39$ to $0.79$, while the exhaustion point $m$
decreases from $4.91$ to $1.46$, substantially reducing the maximum
indemnity $m-d$. In the right panel, where
$\lambda_{\Q}<\lambda_{\P}$, decreasing $\lambda_{\Q}$ from $1.0$
to $0.5$ makes the tail under $\Q$ heavier and lowers the deductible
from $0.40$ to $0.38$. Thus, a heavier tail under $\Q$ places greater
weight on upper losses in the duet expectile and leads to greater
insurance coverage, whereas a lighter tail reduces coverage.

\begin{figure}[t]
\centering
\begin{subfigure}{0.495\linewidth}
    \centering
    \includegraphics[width=0.95\linewidth]{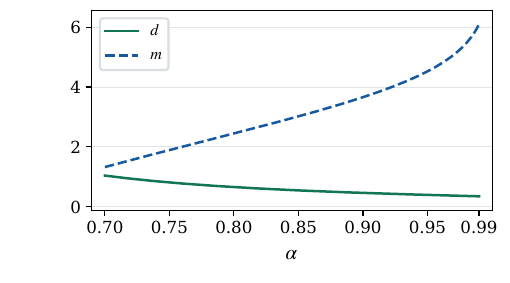}
    \caption{$\lambda_\Q=1.2$}
    \label{fig5:sub1}
\end{subfigure}
\hfill
\begin{subfigure}{0.495\linewidth}
    \centering
    \includegraphics[width=0.95\linewidth]{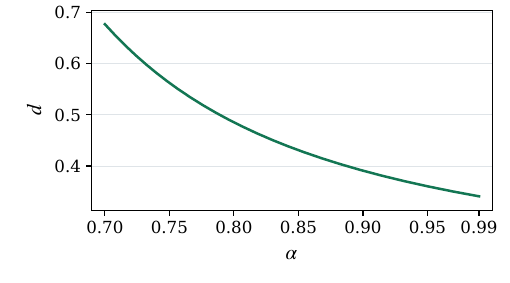}
    \caption{$\lambda_\Q=0.8$}
    \label{fig5:sub2}
\end{subfigure}
\caption{Effects of $\alpha$ on the parameters of the retained-loss function.}
\label{fig:thm61-alpha}
\end{figure}

We next examine the effect of the duet expectile level $\alpha$,
which determines the relative weight assigned to the upper deviation
under $\Q$. In the left panel of Figure~\ref{fig:thm61-alpha}, where
$\lambda_{\Q}=1.2$, increasing $\alpha$ from $0.7$ to $0.99$ lowers
the deductible $d$ from $1.04$ to $0.35$ and raises the exhaustion
point $m$ from $1.33$ to $6.10$, substantially increasing the maximum
indemnity $m-d$. In the right panel, where $\lambda_{\Q}=0.8$, the
deductible decreases from $0.68$ to $0.34$ over the same range of
$\alpha$. Thus, a larger $\alpha$ places greater weight on upper losses
and leads to greater insurance coverage.

\begin{figure}[t]
\centering
\begin{subfigure}{0.495\linewidth}
    \centering
    \includegraphics[width=0.95\linewidth]{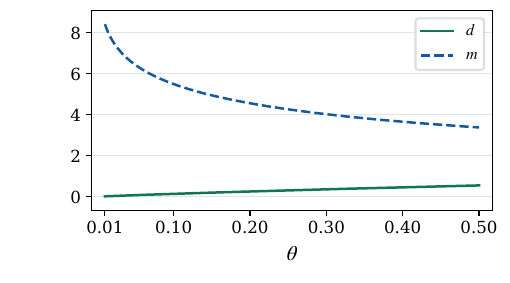}
    \caption{$\lambda_\Q=1.2$}
    \label{fig6:sub1}
\end{subfigure}
\hfill
\begin{subfigure}{0.495\linewidth}
    \centering
    \includegraphics[width=0.95\linewidth]{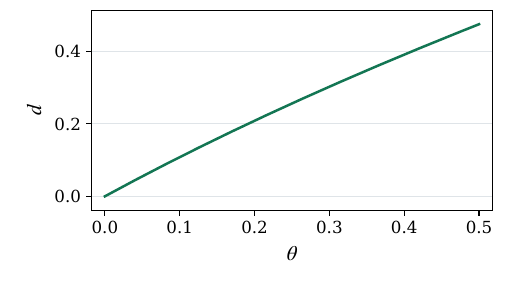}
    \caption{$\lambda_\Q=0.8$}
    \label{fig6:sub2}
\end{subfigure}
\caption{Effects of $\theta$ on the parameters of the retained-loss function.}
\label{fig:thm61-theta}
\end{figure}

Finally, we examine the effect of the safety loading $\theta$. In the
left panel of Figure~\ref{fig:thm61-theta}, where $\lambda_\Q=1.2$,
increasing $\theta$ from $0.025$ to $0.56$ raises the deductible $d$
from $0.01$ to $0.56$ and lowers the upper limit $m$ from $8.42$
to $3.38$, thereby reducing the maximum indemnity $m-d$. In the right
panel, where $\lambda_\Q=0.8$, increasing $\theta$ from $0$ to $0.5$
raises the deductible from $0$ to $0.48$. Thus, a higher safety
loading reduces optimal insurance coverage.

\subsection{Belief heterogeneity in premium pricing}\label{sec:6.2}

We next examine belief heterogeneity in premium pricing under the
distortion premium principle given by \eqref{eq:distortion_pre}. In this
setting, $S_X^\Q(t)=g(S_X^\P(t))$, so the distortion function $g$
captures the difference between the insurer's and the policyholder's
beliefs about the loss distribution. We assume
$S_X^\P(t)=e^{-\lambda_\P t}$ with $\lambda_\P=1$, and set
$\alpha=0.9$ and $\theta=0.4$. We compare three distortion functions.
The benchmark $g_0(u)=u$ corresponds to homogeneous beliefs and the
expected-value premium principle. We also consider the concave distortion
$g_{\ES,\eta}(u)=\min\{u/(1-\eta),1\}$ with $\eta=0.6$, and the convex
distortion $g_\gamma(u)=u^\gamma$ with $\gamma=1.2$. Under all three
specifications, the non-cheapness condition
$(1+\theta)\E^\Q[X]\ge\E[X]$ is satisfied.

\begin{figure}[t]
\centering
\includegraphics[width=0.6\linewidth]{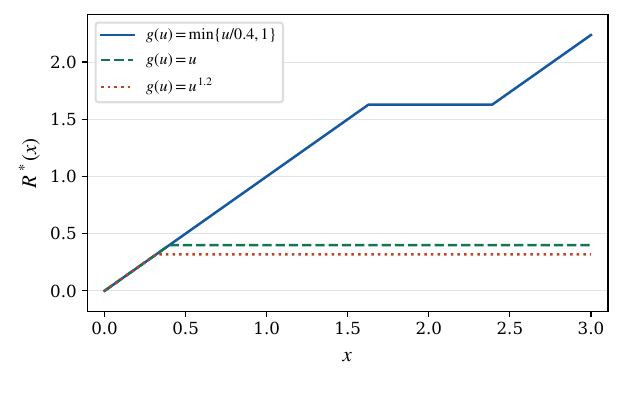}
\caption{Effects of the distortion function $g$ on the optimal
retained-loss function.}
\label{fig:thm62-g}
\end{figure}

Figure~\ref{fig:thm62-g} compares the optimal retained-loss functions
under the three pricing specifications. For the concave distortion
$g_{\ES,\eta}$ with $\eta=0.6$, the optimal retained-loss function is
$R^*(X)=X\wedge d+(X-m)_+$, with $d=1.63$ and $m=2.39$. For the
convex distortion $g_\gamma(u)=u^{1.2}$, the optimal retained-loss
function is $R^*(X)=X\wedge d$, with $d=0.32$. For the homogeneous-belief benchmark in Section~\ref{sec:6.1}, the
expected-value premium principle yields an optimal deductible
$d=0.40$. With the same safety loading, the concave distortion
generates a higher premium than the expected-value principle, whereas
the convex distortion generates a lower premium. Accordingly,
the policyholder purchases less insurance under the concave distortion,
as reflected in the higher deductible and finite upper limit $m$, and
more insurance under the convex distortion, as reflected in the lower
deductible.

\begin{figure}[t]
\centering
\begin{subfigure}{0.495\linewidth}
    \centering
    \includegraphics[width=0.95\linewidth]{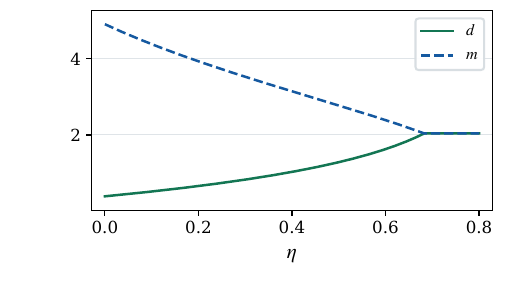}
    \caption{$g(u)=\min\left\{u/(1-\eta),1\right\}$}
    \label{fig8:sub1}
\end{subfigure}
\hfill
\begin{subfigure}{0.495\linewidth}
    \centering
    \includegraphics[width=0.95\linewidth]{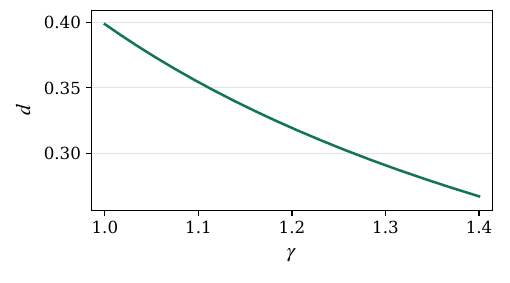}
    \caption{$g(u)=u^\gamma$}
    \label{fig8:sub2}
\end{subfigure}
\caption{Effects of the distortion parameters on the parameters of the
retained-loss function.}
\label{fig:thm62-pa}
\end{figure}

We finally examine the effects of the distortion parameters $\eta$ and
$\gamma$. The left panel of Figure~\ref{fig:thm62-pa} shows the effect
of $\eta$ in the concave distortion $g_{\ES,\eta}$. As $\eta$ increases
from $0$ to $0.7$, the deductible $d$ increases from $0.39$ to $2.04$,
while the upper limit $m$ decreases from $4.91$ to $2.04$. Hence the
covered layer width $m-d$ decreases to zero. When $\eta\ge0.7$, we have
$d=m$, and no insurance is purchased. Since $g_{\ES,\eta}(u)$ is
increasing in $\eta$, a larger $\eta$ assigns greater distorted weight
to loss probabilities and raises the premium for the ceded loss,
thereby reducing optimal insurance coverage. When $\eta=0$,
$g_{\ES,0}(u)=u$, corresponding to the expected-value premium principle.
The resulting optimal contract need not coincide with the particular
stop-loss contract reported in Section~\ref{sec:6.1}, because the
optimizer under the expected-value premium principle need not be unique.

The right panel of Figure~\ref{fig:thm62-pa} shows the effect of
$\gamma$ in the convex distortion $g_\gamma(u)=u^\gamma$, with
$\gamma\in[1,1.4]$, where the upper bound is chosen so that the
non-cheapness condition remains satisfied. As $\gamma$ increases from
$1$ to $1.4$, the deductible decreases from $0.40$ to $0.27$. Since
$u^\gamma$ decreases with $\gamma$ for every $u\in(0,1)$, a larger
$\gamma$ reduces the distorted survival probabilities and lowers the
premium for the ceded loss. The policyholder therefore purchases more
insurance, as reflected in the lower deductible.
\section{Conclusion}\label{sec:7}

This paper develops a variational approach to optimal insurance design
under expectile-based risk preferences and heterogeneous beliefs. By
reformulating expectiles and duet expectiles as scalar-threshold
optimization problems and combining this representation with the
marginal-retention method, we reduce the original infinite-dimensional problem
to a tractable layerwise optimization.

Building on this reduction, we derive general characterizations of the
optimal contract for both duet-expectile preferences and heterogeneous
beliefs in premium pricing. In both settings, the optimal contract admits
a multiple-layer structure, with the associated thresholds fully
characterized. 
Under additional monotonicity conditions, the duet-expectile model yields
either a standard stop-loss contract or a limited stop-loss contract
covering an intermediate loss layer. For heterogeneous beliefs in premium
pricing, we further obtain explicit contract structures under distortion
premium principles. Concave distortions lead to 
limited stop-loss coverage, whereas convex distortions lead to standard
stop-loss coverage. The numerical illustrations provide a detailed analysis
of how the optimal contract responds to belief heterogeneity, the expectile
level, the safety loading, and the distortion parameters.

 Beyond the insurance models considered here, the variational approach
may also be useful for other optimization problems involving expectiles
and heterogeneous beliefs, including distributionally robust insurance,
risk sharing, and portfolio optimization. These extensions are left for
future research.

 
 \noindent
 
 \vspace{1cm}
\noindent{\large {\bf Acknowledgments}}
 \vspace{0.3cm}
\noindent

 The  research   is supported by the National Natural Science Foundation of China (Grant Nos. 12301604 and 12671576).

\appendix
\section{Proofs of Section \ref{sec:2}}

\begin{proof}[Proof of Proposition \ref{pro:1}]
Write $t^*=\ex_\alpha(X)$. Using $\E[(X-t)_+]-\E[(t-X)_+]=\E[X]-t$,  \eqref{eq:ex} can be rearranged as
\begin{equation}\label{ex:rep2}
t^*=\E[X]+\beta\,\E[(X-t^*)_+]
\qquad\text{or, equivalently,}\qquad
t^*=\E[X]+\frac{\beta}{1+\beta}\,\E[(t^*-X)_+].
\end{equation}

(i) Let $\alpha\in[1/2,1)$, so that $\beta\ge0$. If $d\ge t^*$, then trivially $t^*\le (\E[X]+\beta\E[(X-d)_+])\vee d$. If $d<t^*$, then $(X-t^*)_+\le(X-d)_+$, and the first identity in \eqref{ex:rep2} gives
$
t^*\le \E[X]+\beta\E[(X-d)_+].
$
Hence $t^*$ is a lower bound of the objective in \eqref{ex}, and by \eqref{ex:rep2} it is attained at $d=t^*$.

(ii) Let $\alpha\in(0,1/2)$, so that $-1<\beta<0$ and $\beta/(1+\beta)<0$. If $d<t^*$, then $(t^*-X)_+\ge(d-X)_+$, and the second identity in \eqref{ex:rep2} gives
$
t^*\le \E[X]+{\beta}/{(1+\beta)}\E[(d-X)_+].
$
The rest of the argument is the same as in (i).
\end{proof}

\begin{proof}[Proof of Lemma \ref{lem1}]
Since $\E[f(X)]=\E[X]-\E[R_f(X)]$, translation invariance of expectiles gives
$
\ex_\alpha(T_f(X))
=
\ex_\alpha(R_f(X))+(1+\theta)\E[X]-(1+\theta)\E[R_f(X)].
$
As $R_f(X)\ge0$, Proposition~\ref{pro:1}(i) yields
\[
\ex_\alpha(T_f(X))
=
(1+\theta)\E[X]
+
\inf_{d\ge0}
\left\{
H_1(d;R_f)\vee H_2(d;R_f)
\right\},
\]
and the infimum is attained at $d=\ex_\alpha(R_f(X))$. Since $f\mapsto R_f$ is a bijection from $\mathcal F$ onto itself, minimizing over $f\in\mathcal F$ is equivalent to minimizing over $R\in\mathcal F$, and the order of the infima over $d$ and $R$ can be exchanged. Hence \eqref{eq:obj_general} is equivalent to
\begin{equation}\label{eq:obj_generalRi}
\inf_{d\ge0}\inf_{R \in \mathcal{F}}
\left\{
H_1(d;R)\vee H_2(d;R)
\right\},
\end{equation}
in the sense that $f$ solves \eqref{eq:obj_general} if and only if $(\ex_\alpha(R_f(X)),R_f)$ solves \eqref{eq:obj_generalRi}.

It remains to show that $d$ can be restricted to $[0,\ex_\alpha(X)]$. By \eqref{eq:L0}, $d\mapsto \Delta(d;R)$ is strictly decreasing, and $\Delta(d;R_1)\le\Delta(d;R_2)$ whenever $R_1\le R_2$. Moreover, $\Delta(\ex_\alpha(X);X)=0$ by \eqref{ex:rep}. Since $R(X)\le X$, for every $R\in\mathcal F$ and $d\ge\ex_\alpha(X)$, we have $\Delta(d;R)\le \Delta(d;X)\le 0$, that is, $H_1(d;R)\le H_2(d;R)$. As $H_2(d;R)$ is strictly increasing in $d$, for $d>\ex_\alpha(X)$,
$$
H_1(d; R)\vee H_2(d; R)=H_2(d; R)>H_2(\ex_\alpha(X); R)=H_1(\ex_\alpha(X); R)\vee H_2(\ex_\alpha(X); R).
$$
Hence no $d>\ex_\alpha(X)$ is optimal, which gives \eqref{eq:obj_variationalR}.
\end{proof}

\begin{proof}[Proof of Proposition \ref{prop:representation}] 
Let $x_d=\inf\{x\ge0:R(x)\ge d\}$ with $\inf\varnothing=\infty$. Since $R$ is increasing and continuous, $R(t)\ge d$ if and only if $t\ge x_d$. If $x_d=\infty$, then both sides are zero. Otherwise, $R(x_d)=d$, and hence
$
(R(X)-d)_+=\id_{\{X\ge x_d\}}\int_{x_d}^X q(t)\,\mathrm dt.
$
By Tonelli's theorem,
\[
\E[(R(X)-d)_+]
=
\int_{x_d}^\infty q(t)\,\P(X\ge x_d,\,X>t)\,\mathrm dt
=
\int_{x_d}^\infty q(t)S_X(t)\,\mathrm dt
=
\int_0^M \id_{\{R(t)\ge d\}}q(t)S_X(t)\,\mathrm dt,
\]
where the last step uses $S_X(t)=0$ for $t\ge M$.
\end{proof}

\begin{proof}[Proof of Proposition \ref{prop:2}]
Suppose first that $\beta\le\theta$. The function $y\mapsto -\theta y+\beta(y-d)_+$ is decreasing, and $R(X)\le X$. Hence
$
H_1(d;R)=\E[-\theta R(X)+\beta(R(X)-d)_+]\ge \E[-\theta X+\beta(X-d)_+]=H_1(d;U_\infty).
$
Clearly, $H_2(d;R)\ge H_2(d;U_\infty)$. Thus $\widehat R=U_\infty$ dominates $R$.

Suppose now that $\beta>\theta$. Define
$
\widetilde R(x)=x\wedge d+\bigl(R(x)-d\bigr)_+
$ for $x\ge0$.
It is easy to check that $\widetilde R\in\mathcal F$. Since $R(x)\le x$, we have
$R=R\wedge d+(R-d)_+\le\widetilde R$, and $(\widetilde R(x)-d)_+=(R(x)-d)_+$ for all $x\ge0$. Hence $H_i(d;\widetilde R)\le H_i(d;R)$ for $i=1,2$. Let $b= \E[(R(X)-d)_+]$. Then
\[
H_1(d;\widetilde R)=-\theta\,\E[X\wedge d]+(\beta-\theta)b
\quad\text{and}\quad
H_2(d;\widetilde R)=d- (1+\theta)(\E[X\wedge d]+b),
\]
so both depend on $R$ only through $b$. The mapping $m\mapsto\E[(X\wedge m-d)_+]$ is continuous and increasing on $[d,M]$, equal to $0$ at $m=d$ and to $\E[(X-d)_+]\ge b$ at $m=M$. Hence there exists $m\in[d,M]$ such that $\E[(X\wedge m-d)_+]=b$. Since $U_m(x)=x\wedge d+(U_m(x)-d)_+$, the above computation applies to $U_m$, and thus $H_i(d;U_m)=H_i(d;\widetilde R)\le H_i(d;R)$ for $i=1,2$.
\end{proof}

\begin{proof}[Proof of Theorem \ref{thm1}]
If $\beta\leq\theta$, then Proposition~\ref{prop:2} shows that
$U_\infty$ solves the inner problem for every $d$, and hence no insurance is optimal. In this case the bound on $F_X(d)$ in \eqref{eq:d_star} is at least
one. Thus $d^*=\ex_\alpha(X)$, and \eqref{ex:rep} gives
\eqref{eq:m_star} with $m^*=M$.

Suppose that $\beta>\theta$ and fix $d\in[0,\ex_\alpha(X)]$. By Proposition~\ref{prop:2}, it suffices to consider $U_m$ with $m\in[d,M]$. For these retentions,
\[
H_1(d;U_m)
=
(\beta-\theta)\E[X\wedge m]-\beta\E[X\wedge d],
\qquad
H_2(d;U_m)=d-(1+\theta)\E[X\wedge m],
\]
so $H_1(d;U_m)$ is increasing and $H_2(d;U_m)$ is decreasing in $m$, and
$
\Delta(d;U_m)
=
(1+\beta)\E[X\wedge m]
-d-\beta\E[X\wedge d]
$
is continuous and increasing in $m$. At $m=d$, $\Delta(d;U_d)=\E[X\wedge d]-d\le0$. By \eqref{ex:rep},
$
(1+\beta)\E[X]
=
\ex_\alpha(X)
+
\beta\E[X\wedge\ex_\alpha(X)].
$
Since $d\mapsto d+\beta\E[X\wedge d]$ is increasing, $\Delta(d;U_M)\ge0$ for $d\le\ex_\alpha(X)$.
Hence there exists $m(d)\in[d,M]$ such that $\Delta(d;U_{m(d)})=0$, that is,
\begin{equation}\label{eq:md-thm1}
(1+\beta)\E[X\wedge m(d)]
=
d+\beta\E[X\wedge d],
\end{equation}
and, by the monotonicity of $H_1$ and $H_2$ in $m$, $U_{m(d)}$ solves the inner problem.
By \eqref{eq:md-thm1}, the outer problem reduces to minimizing
\[
H_2(d;U_{m(d)})
=
\frac{\beta-\theta}{1+\beta}\,d-\frac{\beta(1+\theta)}{1+\beta}\E[X\wedge d]
\]
over $d\in[0,\ex_\alpha(X)]$. Its right derivative
$
\bigl((\beta-\theta)-\beta(1+\theta)S_X(d)\bigr)/(1+\beta)
$
is increasing in $d$ and is nonpositive if and only if
$F_X(d)\le \theta(1+\beta)/(\beta(1+\theta))$. Therefore, $d^*$ in \eqref{eq:d_star} is a minimizer, and $R^*=U_{m^*}$ with $m^*=m(d^*)$.
\end{proof}

\section{Proofs of Section \ref{sec:4}}

The following lemma is used repeatedly in the proofs of Sections~\ref{sec:4} and~\ref{sec:5}. It formalizes the idea that, when two integral criteria are traded off against each other, it is optimal to fill the layers with the smallest relative cost first.

\begin{lemma}\label{lem:exchange}
Let $I\subseteq[0,\infty)$ be a Borel set and let $a,b:I\to\R$ be Lebesgue integrable. All functions $q:I\to[0,1]$ below are Borel measurable.
\begin{enumerate}[(i)]
\item Let $k\in\R$. If $\widetilde q=1$ on $\{a<kb\}$ and $\widetilde q=0$ on $\{a>kb\}$, then for any $q$,
\[
\int_I a(\widetilde q-q)\,\d t\le k\int_I b(\widetilde q-q)\,\d t.
\]
\item Suppose that $b\ge0$. For $k,c\in[0,\infty]$, let
\[
q_{k,c}(t)=
\begin{cases}
1, & a(t)<k\,b(t),\\
\id_{\{t<c\}}, & a(t)=k\,b(t),\\
0, & a(t)>k\,b(t).
\end{cases}
\]
If $q=1$ a.e.\ on $\{a<0\}$, then there exist $k,c\in[0,\infty]$ such that
\[
\int_I b\,q_{k,c}\,\d t=\int_I b\,q\,\d t
\quad\text{and}\quad
\int_I a\,q_{k,c}\,\d t\le\int_I a\,q\,\d t.
\]
\end{enumerate}
\end{lemma}

\begin{proof}
(i) By assumption, $(a-kb)(\widetilde q-q)\le0$ pointwise. Integrating over $I$ gives the claim.

(ii) Let $B=\int_I bq\,\d t$ and $F(k,c)=\int_I b\,q_{k,c}\,\d t$. For fixed $k<\infty$, the mapping $c\mapsto F(k,c)$ is continuous and increasing, with $F(k,0)=\int_{\{a<kb\}}b\,\d t$ and $F(k,\infty)=\int_{\{a\le kb\}}b\,\d t$. Moreover, $k\mapsto F(k,0)$ is increasing, and $F(0,0)=\int_{\{a<0\}}b\,\d t\le B$ because $q=1$ a.e.\ on $\{a<0\}$. Let
$
k^*=\sup\{k\in[0,\infty):F(k,0)\le B\}.
$

Suppose that $k^*<\infty$. Since $\id_{\{a<kb\}}\uparrow\id_{\{a<k^*b\}}$ as $k\uparrow k^*$ and $\id_{\{a<kb\}}\downarrow\id_{\{a\le k^*b\}}$ on $\{b>0\}$ as $k\downarrow k^*$, the dominated convergence theorem gives
$
F(k^*,0)\le B\le F(k^*,\infty).
$
Hence there exists $c\in[0,\infty]$ such that $F(k^*,c)=B$. Applying (i) with $k=k^*$ and $\widetilde q=q_{k^*,c}$ yields
$\int_I a(q_{k^*,c}-q)\,\d t\le k^*\cdot 0=0$.

Suppose that $k^*=\infty$. Letting $k\to\infty$ in $F(k,0)\le B$ gives $\int_{\{b>0\}} b\,\d t\le B$. Since $q\le 1$, this implies $q=1$ a.e.\ on $\{b>0\}$. Note that $q_{\infty,0}=1$ on $\{b>0\}\cup\{b=0,a<0\}$ and $q_{\infty,0}=0$ on $\{b=0,a\ge0\}$. Hence $F(\infty,0)=B$ and
$
\int_I a(q_{\infty,0}-q)\,\d t=-\int_{\{b=0,\,a\ge0\}}a\,q\,\d t\le0.
$
\end{proof}

\begin{proof}[Proof of Proposition \ref{pro:unique}]
Let
$
\phi(x)= \alpha\, \mathbb E^{\mathbb Q}[(X-x)_+] - (1-\alpha)\,\mathbb E^{\mathbb P}[(x-X)_+]
$ for $x\ge0$.
Then $\phi$ is continuous and decreasing, $\phi(0)=\alpha\E^\Q[X]\ge0$, and $\phi(x)\to-\infty$ as $x\to\infty$. Hence $\phi(x)=0$ has a solution. If there were $x\ge 0$ with $\Q(X>x)=0$ and $\p(X\le x)=0$, then $A=\{X>x\}$ would satisfy $\p(A)=1$ and $\Q(A)=0$, a contradiction. Therefore,
$$ \phi'_+(x) = -\alpha\,\mathbb Q(X>x) - (1-\alpha)\,\mathbb P(X\le x)<0 ~~\mbox{for all}~~ x\ge 0,$$
so $\phi$ is strictly decreasing and the solution is unique.
\end{proof}

\begin{proof}[Proof of Proposition \ref{pro:11}]
Write $t^*=\exd_\alpha(X)$. The set of solutions of \eqref{eq:ex0} is closed, so $t^*$ solves \eqref{eq:ex0}.

(i) Using $\E^\P[(t-X)_+]=t-\E^\P[X]+\E^\P[(X-t)_+]$, equation \eqref{eq:ex0} at $x=t^*$ can be written as
$
t^*=\E^\P[X]+h_1(t^*)
$, where
$$
h_1(d)=\frac{\alpha}{1-\alpha}\E^\Q[(X-d)_+]-\E^\P[(X-d)_+],\qquad d\ge0.
$$
The right derivative of $h_1$ is $\P(X>d)-\frac{\alpha}{1-\alpha}\Q(X>d)\le0$ for $d\in[0,t^*]$, so $h_1$ is decreasing on $[0,t^*]$. Hence, for $d<t^*$, we have $t^*\le \E^\P[X]+h_1(d)$, while for $d\ge t^*$, trivially $t^*\le d$. Thus $t^*$ is a lower bound of the objective in \eqref{ex11}, and it is attained at $d=t^*$.

(ii) Similarly, using $\E^\Q[(X-t)_+]=\E^\Q[X]-t+\E^\Q[(t-X)_+]$, equation \eqref{eq:ex0} at $x=t^*$ can be written as
$
t^*=\E^\Q[X]+h_2(t^*)
$, where
$$
h_2(d)=\E^\Q[(d-X)_+]-\frac{1-\alpha}{\alpha}\E^\P[(d-X)_+],\qquad d\ge0.
$$
The right derivative of $h_2$ is $\Q(X\le d)-\frac{1-\alpha}{\alpha}\P(X\le d)\le0$ for $d\in[0,t^*]$. The rest of the argument is the same as in (i).
\end{proof}

\begin{proof}[Proof of Lemma \ref{lem:2}]
Let $R\in\mathcal F$. Since $\alpha\Q\ge(1-\alpha)\P$, the condition of Proposition~\ref{pro:11}(i) holds for $R(X)$, and hence
\[
\exd_\alpha(R(X))
=
\inf_{d\ge0}
\left\{
\left(
\mathbb E[R(X)]
+\frac{\alpha}{1-\alpha}
\mathbb E^{\mathbb Q}[(R(X)-d)_+]
-\mathbb E[(R(X)-d)_+]
\right)
\vee d
\right\},
\]
with the infimum attained at $d=\exd_\alpha(R(X))$. By the translation invariance of the duet expectile and the same arguments as in the proof of Lemma~\ref{lem1}, problem \eqref{eq:obj_general1} is equivalent to
$
\inf_{d\ge0}\inf_{R\in\mathcal F}
\{H_1(d;R)\vee H_2(d;R)\}.
$

It remains to show that $d$ can be restricted to $[0,\exd_\alpha(X)]$. By \eqref{eq:f-s}, $\Delta(d;R)$ is decreasing in $d$ and increasing in $R$. By Proposition~\ref{pro:unique}, $\exd_\alpha(X)$ is the unique zero of $d\mapsto \Delta(d;X)$, and hence $\Delta(d;R)\le\Delta(d;X)\le0$ for all $d\ge\exd_\alpha(X)$ and $R\in\mathcal F$. Since $H_2(d;R)$ is strictly increasing in $d$, the same argument as in the proof of Lemma~\ref{lem1} shows that no $d>\exd_\alpha(X)$ is optimal.
\end{proof}

\begin{proof}[Proof of Theorem \ref{thm2}]
Fix $d\in[0,\exd_\alpha(X)]$ and $R\in\mathcal F$ with marginal retention $q$. We modify $R$ without increasing $H_1(d;R)$ or $H_2(d;R)$. Let $\overline R(x)=R(x\wedge M_\P)$. Then $\overline R\in\mathcal F$, $\overline R\le R$, and $\overline R(X)=R(X)$ $\P$-a.s. Hence the $\P$-expectations in $H_1$ and $H_2$ are unchanged, while $\E^\Q[(\overline R(X)-d)_+]\le\E^\Q[(R(X)-d)_+]$. Therefore, we may assume that $q=0$ on $[M_\P,\infty)$.

If $d\ge M_\P$, then $R(X)\le X\wedge M_\P\le d$, so that $H_1(d;R)=-\theta\E[R(X)]$ and $H_2(d;R)=d-(1+\theta)\E[R(X)]$. Both are minimized by $R(x)=x\wedge M_\P$, which coincides with $R_{k,c}$ for all $k,c$. Suppose now that $d<M_\P$, and let $\widetilde R(x)=x\wedge d+(R(x)-d)_+$. As in the proof of Proposition~\ref{prop:2}, $\widetilde R\in\mathcal F$, $\widetilde R\ge R$, and $(\widetilde R-d)_+=(R-d)_+$. Moreover, $\widetilde R$ is constant on $[M_\P,\infty)$. Hence $H_i(d;\widetilde R)\le H_i(d;R)$ for $i=1,2$, and we may assume that $q=1$ on $[0,d)$.

Under the two reductions above, $R(t)\ge d$ if and only if $t\ge d$, and $q=0$ on $[M_\P,M_\Q)$. By Proposition~\ref{prop:representation}, applied under both $\P$ and $\Q$,
\begin{equation}\label{eq:H-layers}
H_1(d;R)=-\theta\int_0^d S_X^\P(t)\,\d t+\int_d^{M_\P}\psi(t)S_X^\P(t)q(t)\,\d t,
\quad
H_2(d;R)=d-(1+\theta)\int_0^{M_\P} S_X^\P(t)q(t)\,\d t.
\end{equation}
Raising $q$ to $1$ on $\{t\in[d,M_\P):\psi(t)<0\}$ decreases both $H_1$ and $H_2$, so we may further assume that $q=1$ on this set. Apply Lemma~\ref{lem:exchange}(ii) on $I=[d,M_\P)$ with $a=\psi S_X^\P$ and $b=S_X^\P$; both are integrable because $X\in\mathcal X$. On $I$, the function $q_{k,c}$ in Lemma~\ref{lem:exchange} coincides with $R'_{k,c}$ in \eqref{eq:rkcq}. Hence there exist $k,c\in[0,\infty]$ such that $H_2(d;R_{k,c})=H_2(d;R)$ and $H_1(d;R_{k,c})\le H_1(d;R)$. This proves the first statement.

Finally, let $R$ satisfy the reductions above. Since $R'_{0,0}=0$ on $\{t\in[d,M_\P):\psi(t)\ge0\}$ and $R'_{0,0}=1$ elsewhere, \eqref{eq:H-layers} gives $H_1(d;R)\ge H_1(d;R_{0,0})$. If $\Delta(d;R_{0,0})\ge0$, then
$
H_1(d;R)\vee H_2(d;R)\ge H_1(d;R_{0,0})=H_1(d;R_{0,0})\vee H_2(d;R_{0,0}),
$
so $R_{0,0}$ is optimal.
\end{proof}

\begin{proof}[Proof of Proposition \ref{prop:4.3}]
Let $\overline d=\exd_\alpha(X\wedge M_\P)$, and note that $\overline d\le\exd_\alpha(X)$ by monotonicity.

We first show that $d$ can be restricted to $[0,\overline d]$. As in the proof of Theorem~\ref{thm2}, we may restrict to $R\in\mathcal F$ with $R(x)=R(x\wedge M_\P)\le x\wedge M_\P$. For such $R$ and $d\ge\overline d$, we have $\Delta(d;R)\le\Delta(d;X\wedge M_\P)\le0$, where the last inequality follows from Proposition~\ref{pro:unique} applied to $X\wedge M_\P$. As in the proof of Lemma~\ref{lem1}, no $d>\overline d$ is optimal.

Fix $d\in[0,\overline d]$. By Theorem~\ref{thm2}, it suffices to consider $R_{k,c}$ with $k,c\in[0,\infty]$. Order the pairs $(k,c)$ lexicographically. If $(k,c)$ precedes $(k',c')$, then $R'_{k,c}\le R'_{k',c'}$, and the two differ only on layers with $\psi\ge k\ge0$. By \eqref{eq:H-layers}, $H_1(d;R_{k,c})$ is increasing, $H_2(d;R_{k,c})$ is decreasing, and hence $\Delta(d;R_{k,c})$ is increasing in $(k,c)$.

If $\Delta(d;R_{0,0})\ge0$, then $V(d)=H_1(d;R_{0,0})$ by Theorem~\ref{thm2}. Suppose that $\Delta(d;R_{0,0})<0$. If $k^*=k^*(d)<\infty$, then, as in the proof of Lemma~\ref{lem:exchange}(ii), the dominated convergence theorem gives
$
\Delta(d;R_{k^*,0})\le0\le\Delta(d;R_{k^*,\infty}),
$
and the continuity of $c\mapsto \Delta(d;R_{k^*,c})$ ensures the existence of $c^*$. If $k^*=\infty$, then $R_{k,0}\uparrow X\wedge M_\P$ as $k\to\infty$, so $\Delta(d;X\wedge M_\P)\le0$. Since also $\Delta(d;X\wedge M_\P)\ge0$ for $d\le\overline d$, we obtain $\Delta(d;R_{\infty,c})=\Delta(d;X\wedge M_\P)=0$ for every $c$. In both cases, $\Delta(d;R_{k^*,c^*})=0$. For $(k,c)$ preceding $(k^*,c^*)$, we have $\Delta(d;R_{k,c})\le0$ and hence
$
H_1(d;R_{k,c})\vee H_2(d;R_{k,c})=H_2(d;R_{k,c})\ge H_2(d;R_{k^*,c^*}).
$
For $(k,c)$ following $(k^*,c^*)$, we have $\Delta(d;R_{k,c})\ge0$ and hence the objective equals $H_1(d;R_{k,c})\ge H_1(d;R_{k^*,c^*})$. Therefore, $V(d)=H_1(d;R_{k^*,c^*})=H_2(d;R_{k^*,c^*})$.

Finally, for every $R\in\mathcal F$, $d\mapsto H_1(d;R)$ and $d\mapsto H_2(d;R)$ are Lipschitz continuous with constants $1/(1-\alpha)$ and $1$, respectively. Thus $V$ is Lipschitz continuous on the compact interval $[0,\overline d]$, and a minimizer $d^*$ exists.
\end{proof}

\begin{proof}[Proof of Proposition \ref{prop:5}]
Write $M=M_\P=M_\Q$. Since $r$ is decreasing, so is $\psi$, and $\psi\ge0$ on $[0,\widehat m)$, $\psi<0$ on $(\widehat m,M)$. Fix $d\in[0,\exd_\alpha(X)]$. For every $k$, the set $\{t\in[d,M):\psi(t)<k\}$ is an upper subinterval of $[d,M)$, and $\{t\in[d,M):\psi(t)=k\}$ is an interval lying immediately below it. By \eqref{eq:H-layers}, on $\{\psi=k\}$, $H_1$ and $H_2$ depend on $R'_{k,c}$ only through $\int_{\{\psi=k\}}S_X^\P R'_{k,c}\,\d t$. Hence $\id_{\{t<c\}}$ in \eqref{eq:rkcq} can be replaced by $\id_{\{t>\widetilde c\}}$ for a suitable $\widetilde c$ without changing $H_1$ or $H_2$. The resulting retention is $W_{d,m}$ for some $m\in[d,\widehat m\vee d]$, because $R'_{k,c}=1$ on $(\widehat m,M)$. Therefore, the inner problem reduces to minimizing $H_1(d;W_{d,m})\vee H_2(d;W_{d,m})$ over $m\in[d,\widehat m\vee d]$.

For $m\ge d$,
\begin{align*}
H_1(d;W_{d,m})&=-\theta\E[X\wedge d]-(1+\theta)\E[(X-m)_+]+\frac{\alpha}{1-\alpha}\E^\Q[(X-m)_+],\\
H_2(d;W_{d,m})&=d-(1+\theta)\bigl(\E[X\wedge d]+\E[(X-m)_+]\bigr).
\end{align*}
The right derivative of $H_1(d;W_{d,m})$ with respect to $m$ is $-\psi(m)S_X^\P(m)\le0$ for $m<\widehat m$. Thus, on $[d,\widehat m\vee d]$, $H_1(d;W_{d,m})$ is decreasing and $H_2(d;W_{d,m})$ is increasing in $m$. Moreover, $\Delta(d;W_{d,m})$ is continuous and decreasing in both $d$ and $m$, and $\Delta(d;W_{d,d})=\Delta(d;X)\ge0$ for $d\le\exd_\alpha(X)$.

Suppose that $\widehat m\le\exd_\alpha(X)$. If $d\ge\widehat m$, then the only candidate is $W_{d,d}=X$. If $d<\widehat m$, then $\Delta(d;W_{d,m})\ge\Delta(\widehat m;X)\ge0$ for all $m\in[d,\widehat m]$, so the objective equals $H_1(d;W_{d,m})\ge H_1(d;W_{d,\widehat m})$. A direct calculation gives
$
H_1(d;W_{d,\widehat m})-H_1(\widehat m;X)=\theta\bigl(\E[X\wedge \widehat m]-\E[X\wedge d]\bigr)\ge0,
$
and the objective at $(\widehat m,X)$ equals $H_1(\widehat m;X)$. Hence $X$ is optimal, that is, $R^*=U_\infty$.

Suppose that $\widehat m>\exd_\alpha(X)$. Then $m$ ranges over $[d,\widehat m]$ for every $d\le\exd_\alpha(X)$. Since $\Delta(\exd_\alpha(X);W_{\exd_\alpha(X),\widehat m})\le\Delta(\exd_\alpha(X);X)=0$, $\widehat d$ is well defined. By continuity and monotonicity, $\Delta(d;W_{d,\widehat m})>0$ for $d<\widehat d$, $\Delta(d;W_{d,\widehat m})\le0$ for $d\ge\widehat d$, and $\Delta(\widehat d;W_{\widehat d,\widehat m})=0$ if $\widehat d>0$. If $d<\widehat d$, then $\Delta(d;W_{d,m})>0$ for all $m\le\widehat m$, so the objective is bounded from below by
$
H_1(d;W_{d,\widehat m})\ge H_1(\widehat d;W_{\widehat d,\widehat m}),
$
which is the objective at $(\widehat d,W_{\widehat d,\widehat m})$. Hence it suffices to consider $d\in[\widehat d,\exd_\alpha(X)]$. For such $d$, $\Delta(d;W_{d,\widehat m})\le0\le\Delta(d;W_{d,d})$, so $m(d)$ exists. By the monotonicity of $H_1$ and $H_2$ in $m$, $W_{d,m(d)}$ solves the inner problem with value $H_2(d;W_{d,m(d)})$, which is the objective in \eqref{eq:d_star0}.
\end{proof}

\begin{proof}[Proof of Proposition \ref{prop:6}]
Write $M=M_\P=M_\Q$. Since $r$ is increasing, so is $\psi$, and $\psi<0$ on $[0,\widehat m)$, $\psi\ge0$ on $[\widehat m,M)$. Fix $d\in[0,\exd_\alpha(X)]$. For every $k$, the set $\{t\in[d,M):\psi(t)<k\}$ is an initial subinterval of $[d,M)$, followed by the interval $\{t\in[d,M):\psi(t)=k\}$. Hence, by \eqref{eq:rkcq}, $R_{k,c}=U_m$ for some $m\in[\widehat m\vee d,M]$, and the inner problem reduces to minimizing $H_1(d;U_m)\vee H_2(d;U_m)$ over $m\in[\widehat m\vee d,M]$.

For $m\ge d$,
\begin{align*}
H_1(d;U_m)&=-\theta\E[X\wedge m]-\E[X\wedge m-X\wedge d]+\frac{\alpha}{1-\alpha}\E^\Q[X\wedge m-X\wedge d],\\
H_2(d;U_m)&=d-(1+\theta)\E[X\wedge m].
\end{align*}
The right derivative of $H_1(d;U_m)$ with respect to $m$ is $\psi(m)S_X^\P(m)\ge0$ for $m\ge\widehat m$. Thus, on $[\widehat m\vee d,M]$, $H_1(d;U_m)$ is increasing and $H_2(d;U_m)$ is decreasing in $m$, so $\Delta(d;U_m)$ is continuous and increasing in $m$. Moreover, $\Delta(d;U_m)$ is decreasing in $d$.
If $\widehat m=\infty$, the reduction above leaves only $U_\infty$.
In that case $\widehat d=\exd_\alpha(X)$, and no insurance is optimal.
We may therefore suppose that $\widehat m<\infty$.
Since $\Delta(0;U_{\widehat m})=\frac{\alpha}{1-\alpha}\E^\Q[X\wedge\widehat m]\ge0$ and $\Delta(\exd_\alpha(X);U_{\widehat m})\le\Delta(\exd_\alpha(X);X)=0$, $\widehat d$ is well defined and $\Delta(\widehat d;U_{\widehat m})=0$. Moreover, $\widehat d\le\widehat m$, because $\Delta(\widehat m;U_{\widehat m})=-\E[(\widehat m-X)_+]\le0$.

If $d<\widehat d$, then $\Delta(d;U_m)\ge\Delta(d;U_{\widehat m})>0$ for all $m\ge\widehat m$, so the objective equals $H_1(d;U_m)\ge H_1(d;U_{\widehat m})$. The right derivative of $d\mapsto H_1(d;U_{\widehat m})$ equals $S_X^\P(d)-\frac{\alpha}{1-\alpha}S_X^\Q(d)\le0$ by $\alpha\Q\ge(1-\alpha)\P$. Hence
$
H_1(d;U_{\widehat m})\ge H_1(\widehat d;U_{\widehat m})=H_1(\widehat d;U_{\widehat m})\vee H_2(\widehat d;U_{\widehat m}),
$
and it suffices to consider $d\in[\widehat d,\exd_\alpha(X)]$. For such $d$, we have $\Delta(d;U_{\widehat m\vee d})\le0$ (if $d>\widehat m$, then $\Delta(d;U_d)=-\E[(d-X)_+]$) and $\Delta(d;U_M)=\Delta(d;X)\ge0$, so $m(d)$ exists. By the monotonicity of $H_1$ and $H_2$ in $m$, $U_{m(d)}$ solves the inner problem with value $H_2(d;U_{m(d)})$, which is the objective in \eqref{eq:d_starm}.
\end{proof}

\section{Proofs of Section \ref{sec:5}}

\begin{proof}[Proof of Lemma \ref{lem:4}]
Fix $R\in\mathcal F$. Since $\beta>0$, $H_1(d;R)$ is decreasing and $H_2(d;R)$ is strictly increasing in $d$. Moreover, $H_1(d;R)-H_2(d;R)=\Delta(d;R)$ vanishes at $d=\ex_\alpha(R(X))$ by \eqref{ex:rep} applied to $R(X)$. Hence
$
\inf_{d\ge0}\{H_1(d;R)\vee H_2(d;R)\}
$
is attained at $d=\ex_\alpha(R(X))$. The value $\ex_\alpha(R(X))$ lies in $[\essinf_\P R(X),\esssup_\P R(X)]$, and it equals one of the endpoints only if $R(X)$ is a.s.\ constant. Since $R$ is continuous and increasing, it follows that there exists $d_0\ge0$ with $R(d_0)=\ex_\alpha(R(X))$. Therefore,
$
\inf_{d_0\ge0}\{G_1(d_0;R)\vee G_2(d_0;R)\}\le\inf_{d\ge0}\{H_1(d;R)\vee H_2(d;R)\}.
$
The reverse inequality is trivial because $R(d_0)\ge0$. Taking the infimum over $R\in\mathcal F$ completes the proof.
\end{proof}

Throughout the proofs of Theorem~\ref{thm:5.1} and Proposition~\ref{prop:5.1}, fix $d_0\in[0,M]$ and let
\begin{equation}\label{eq:w}
w_1(t)=S_X^\P(t)-(1+\theta)S_X^\Q(t)+\beta S_X^\P(t)\id_{\{t\ge d_0\}},
\qquad
w_2(t)=\id_{\{t<d_0\}}-(1+\theta)S_X^\Q(t),
\qquad t\ge0.
\end{equation}
Let $R\in\mathcal F$ have marginal retention $q$. Since $R(t)\ge R(d_0)$ for $t\ge d_0$, and $q=0$ a.e.\ on $\{t<d_0:R(t)=R(d_0)\}$, Proposition~\ref{prop:representation} gives
\begin{equation}\label{eq:G-layers}
G_1(d_0;R)=\int_0^M w_1(t)q(t)\,\d t,
\qquad
G_2(d_0;R)=\int_0^M w_2(t)q(t)\,\d t.
\end{equation}
In terms of \eqref{eq:w}, the marginal retention in Theorem~\ref{thm:5.1} equals $1$ if $w_2<k_1(-w_1)$ on $[0,d_0)$ and if $w_1<k_2(-w_2)$ on $[d_0,M)$, and it equals $0$ if the reverse strict inequalities hold. Note that $w_2-w_1=1-S_X^\P\ge0$ on $[0,d_0)$ and $w_2=-(1+\theta)S_X^\Q<0$ on $[d_0,M)$.

\begin{proof}[Proof of Theorem \ref{thm:5.1}]
By \eqref{eq:G-layers}, $q$ can be modified separately on $[0,d_0)$ and on $[d_0,M)$.

Consider first the layers in $[0,d_0)$. On $\{t<d_0:w_2(t)<0\}$, we have $w_1\le w_2<0$, so setting $q=1$ decreases both $G_1$ and $G_2$. On $\{t<d_0:w_1(t)\ge0\}$, we have $w_2\ge w_1\ge0$, so setting $q=0$ decreases both. Apply Lemma~\ref{lem:exchange}(ii) on $I_1=\{t<d_0:w_1(t)<0\}$ with $a=w_2$ and $b=-w_1>0$. This yields $k_1,c_1\in[0,\infty]$ such that the marginal retention $q_{k_1,c_1}$ satisfies
$
\int_{I_1}w_1q_{k_1,c_1}\,\d t=\int_{I_1}w_1q\,\d t
$
and
$
\int_{I_1}w_2q_{k_1,c_1}\,\d t\le\int_{I_1}w_2q\,\d t.
$
On $I_1$, $q_{k_1,c_1}$ coincides with the rule in Theorem~\ref{thm:5.1}. On $\{t<d_0:w_1(t)\ge0\}$, the rule gives $q=0$ except on $\{w_1=w_2=0\}$, where the value of $q$ affects neither $G_1$ nor $G_2$.

Consider next the layers in $[d_0,M)$. On $\{t\ge d_0:w_1(t)<0\}$, setting $q=1$ decreases both $G_1$ and $G_2$. Apply Lemma~\ref{lem:exchange}(ii) on $I_2=[d_0,M)$ with $a=w_1$ and $b=-w_2>0$. This yields $k_2,c_2\in[0,\infty]$ such that
$
\int_{I_2}w_2q_{k_2,c_2}\,\d t=\int_{I_2}w_2q\,\d t
$
and
$
\int_{I_2}w_1q_{k_2,c_2}\,\d t\le\int_{I_2}w_1q\,\d t,
$
and $q_{k_2,c_2}$ coincides with the rule in Theorem~\ref{thm:5.1} on $I_2$.

Combining the two regions, and noting that $\id_{\{t<c_i\}}$ and $\id_{\{t\le c_i\}}$ differ only on a null set, we obtain $G_i(d_0;R_{k_1,c_1,k_2,c_2})\le G_i(d_0;R)$ for $i=1,2$. 
\end{proof}

\begin{proof}[Proof of Proposition \ref{prop:5.1}]
For $d_0\ge0$, let
$
v(d_0)=\inf_{R\in\mathcal F}\{G_1(d_0;R)\vee G_2(d_0;R)\}.
$

We first show that it suffices to consider $d_0\in[0,M]$. Suppose that $M<\infty$ and $d_0>M$. For every $R\in\mathcal F$, $R(d_0)\ge R(M)\ge R(X)$ $\P$-a.s., and hence
$
G_2(d_0;R)-G_1(d_0;R)=R(d_0)-\E[R(X)]\ge0.
$
Since $G_2(\cdot\,;R)$ is increasing, $G_1(d_0;R)\vee G_2(d_0;R)=G_2(d_0;R)\ge G_2(M;R)=G_1(M;R)\vee G_2(M;R)$.

Fix $d_0\in[0,M]$. By the proof of Theorem~\ref{thm:5.1}, the parameters $(k_1,c_1)$ affect $q$ only on $\{t<d_0:w_1<0\le w_2\}$, where $q$ is increasing in $(k_1,c_1)$ with respect to the lexicographic order. Hence, by \eqref{eq:G-layers}, increasing $(k_1,c_1)$ decreases $G_1$ and increases $G_2$. Similarly, $(k_2,c_2)$ affects $q$ only on $\{t\ge d_0:w_1\ge0\}$, where $w_1\ge0>w_2$, so increasing $(k_2,c_2)$ increases $G_1$ and decreases $G_2$. Consequently, for every retention $R$ in the family of Theorem~\ref{thm:5.1},
\begin{equation}\label{eq:extreme}
G_1(d_0;R_{\infty,0,0,0})\le G_1(d_0;R)\le G_1(d_0;R_{0,0,\infty,0}),
\qquad
G_2(d_0;R_{0,0,\infty,0})\le G_2(d_0;R)\le G_2(d_0;R_{\infty,0,0,0}).
\end{equation}
Since $R'_{\infty,0,0,0}$ and $R'_{0,0,\infty,0}$ minimize $w_1q$ and $w_2q$ pointwise, respectively, up to layers where the integrand vanishes, the two lower bounds in \eqref{eq:extreme} hold for every $R\in\mathcal F$.

If $G_1(d_0;R_{0,0,\infty,0})<G_2(d_0;R_{0,0,\infty,0})$, then by \eqref{eq:extreme}, $R_{0,0,\infty,0}$ minimizes $G_2$ over $\mathcal F$ and satisfies $G_1<G_2$, so it is optimal and $v(d_0)=G_2(d_0;R_{0,0,\infty,0})$. Similarly, if $G_1(d_0;R_{\infty,0,0,0})>G_2(d_0;R_{\infty,0,0,0})$, then $R_{\infty,0,0,0}$ is optimal and $v(d_0)=G_1(d_0;R_{\infty,0,0,0})$.

Suppose that neither case occurs. Set
$D(k)=(G_1-G_2)(d_0;R_{k,0,1/k,0})$ for $k\in[0,\infty]$.
Then $D$ is decreasing, $D(0)\ge0$ and $D(\infty)\le0$.
At $k^*=k^*(d_0)$ the threshold rules give
\[
 (G_1-G_2)(d_0;R_{k^*,0,1/k^*,\infty})\ge0,
 \qquad
 (G_1-G_2)(d_0;R_{k^*,\infty,1/k^*,0})\le0.
\]
For $k^*>0$, the first inequality follows by letting
$k\uparrow k^*$ in $D(k)>0$ and applying the dominated
convergence theorem. If $k^*=0$, it follows directly from
$D(0)\ge0$. Similarly, for $k^*<\infty$, the second inequality
follows by letting $k\downarrow k^*$ in $D(k)\le0$.
If $k^*=\infty$, it follows directly from $D(\infty)\le0$.
The difference $G_1-G_2$ is continuous in $(c_1,c_2)$. Moving first $c_2$ from $\infty$ to $0$ and then $c_1$ from $0$ to $\infty$, we find $c_1^*,c_2^*$ such that $\overline R=R_{k^*,c_1^*,1/k^*,c_2^*}$ satisfies $G_1(d_0;\overline R)=G_2(d_0;\overline R)=:\overline v$.

We show that $\overline R$ is optimal over $\mathcal F$. If $k^*=0$, then $\overline R'$ coincides with $R'_{0,0,\infty,0}$ except on the layers where $w_2=0$, so $\overline R$ minimizes $G_2$ over $\mathcal F$, and hence $G_1(d_0;R)\vee G_2(d_0;R)\ge G_2(d_0;R)\ge\overline v$ for all $R\in\mathcal F$. The case $k^*=\infty$ is symmetric, with $G_1$ in place of $G_2$. If $0<k^*<\infty$, then, by the observations after \eqref{eq:G-layers}, $\overline R'=1$ on $\{w_1<-w_2/k^*\}$ and $\overline R'=0$ on $\{w_1>-w_2/k^*\}$. Lemma~\ref{lem:exchange}(i) with $a=w_1$, $b=-w_2$ and $k=1/k^*$ gives, for every $R\in\mathcal F$,
\[
\overline v-G_1(d_0;R)\le\frac{1}{k^*}\bigl(G_2(d_0;R)-\overline v\bigr).
\]
Hence $G_1(d_0;R)\vee G_2(d_0;R)\ge\overline v$, that is, $\overline R$ is optimal and $v(d_0)=G_1(d_0;\overline R)$.

It remains to optimize over $d_0$. By \eqref{eq:G-layers},
\[
\begin{aligned}
(G_1-G_2)(d_0;R_{\infty,0,0,0})
&=\int_0^{d_0}(S_X^\P-1)\id_{\{S_X^\P<(1+\theta)S_X^\Q\}}\,\d t
+\int_{d_0}^M(1+\beta)S_X^\P\id_{\{(1+\beta)S_X^\P<(1+\theta)S_X^\Q\}}\,\d t,\\
(G_1-G_2)(d_0;R_{0,0,\infty,0})
&=\int_0^{d_0}(S_X^\P-1)\id_{\{1<(1+\theta)S_X^\Q\}}\,\d t
+(1+\beta)\int_{d_0}^M S_X^\P\,\d t.
\end{aligned}
\]
Both are continuous and decreasing in $d_0$, and the first is no larger than the second. Hence $d_1\le d_2$. Moreover, $d_0\mapsto G_1(d_0;R_{\infty,0,0,0})$ is decreasing and $d_0\mapsto G_2(d_0;R_{0,0,\infty,0})$ is increasing, since their integrands on $[0,d_0)$ are no larger, respectively no smaller, than those on $[d_0,M)$.

If $d_0<d_1$, then, by the solution of the inner problem and continuity,
$
v(d_0)=G_1(d_0;R_{\infty,0,0,0})\ge G_1(d_1;R_{\infty,0,0,0})\ge v(d_1).
$
Similarly, $v(d_0)\ge v(d_2)$ for $d_0>d_2$. Hence it suffices to minimize $v$ over $[d_1,d_2]$, where the solution of the inner problem gives the representation of $v$ in the statement.

It remains to show that the minimum is attained. For every $R\in\mathcal F$, $d_0\mapsto G_1(d_0;R)$ and $d_0\mapsto G_2(d_0;R)$ are Lipschitz continuous with constants $\beta$ and $1$, so $v$ is continuous. If $d_2<\infty$, the claim follows from compactness. Suppose that $d_2=M=\infty$. Then $(G_1-G_2)(d_0;R_{0,0,\infty,0})\ge0$ for all $d_0\ge 0$.
If $d_1=\infty$, $(G_1-G_2)(d_0;R_{\infty,0,0,0})>0$ for all $d_0\ge 0$. Its positive tail integral would require
$w_1<0$ in the upper region on a set of positive measure with $0<S_X^\P<1$. On those same layers, the lower-region coefficient $S^\P_X-(1+\theta)S^\Q_X$ is negative. Hence, letting $d_0\to\infty$ makes the first integral strictly negative thereafter, while the positive tail integral tends to zero. This gives a contradiction and $d<\infty$.
Moreover, letting $d_0\to\infty$ in the formula above shows that $\int_A(1-S_X^\P)\,\d t=0$, where $A=\{t:(1+\theta)S_X^\Q(t)>1\}$ is a bounded interval. Choose $\overline d\ge d_1$ with $A\subseteq[0,\overline d)$, and let $\widetilde R(x)=\int_0^x\id_A(t)\,\d t$. For $d_0\ge\overline d$, \eqref{eq:G-layers} gives
\[
G_1(d_0;R_{0,0,\infty,0})=G_1(\overline d;\widetilde R)+\int_{d_0}^\infty w_1\,\d t,
\qquad
G_2(d_0;R_{0,0,\infty,0})=G_2(\overline d;\widetilde R)-(1+\theta)\int_{d_0}^\infty S_X^\Q\,\d t,
\]
where the two constants on the right-hand sides coincide, since $\int_A(1-S_X^\P)\,\d t=0$ implies $G_1(\overline d;\widetilde R)=G_2(\overline d;\widetilde R)$. Since
$
G_2(d_0;R_{0,0,\infty,0})\le v(d_0)\le G_1(d_0;R_{0,0,\infty,0})
$ by the definition of $v(d_0)$ and \eqref{eq:extreme},
we obtain $v(d_0)\to G_1(\overline d;\widetilde R)\ge v(\overline d)$ as $d_0\to\infty$. Hence, the infimum of the continuous function $v$ over $[d_1,\infty)$ is attained over $[d_1,\bar d]$.
\end{proof}

In the proofs of Propositions~\ref{prop:concave-distortion} and~\ref{prop:5.3}, write $S=S_X^\P$, so that $S_X^\Q=g(S)$, and note that $M=M_\P=M_\Q$. For $m\ge d$, we have $(W_{d,m}(X)-d)_+=(X-m)_+$ and $(U_m(X)-d)_+=X\wedge m-X\wedge d$, and hence
\begin{equation}\label{eq:J-W}
\begin{aligned}
H_1(d;W_{d,m})&=\int_0^d\bigl(S-(1+\theta)g(S)\bigr)\,\d t-\int_m^M\kappa(t)\,\d t,\\
H_2(d;W_{d,m})&=d-(1+\theta)\int_0^d g(S)\,\d t-(1+\theta)\int_m^M g(S)\,\d t,\\
H_1(d;U_m)&=\int_0^d\bigl(S-(1+\theta)g(S)\bigr)\,\d t-\int_d^m\kappa(t)\,\d t,\\
H_2(d;U_m)&=d-(1+\theta)\int_0^m g(S)\,\d t.
\end{aligned}
\end{equation}
Moreover, $\Delta(d;W_{d,m})=\E[X\wedge d]+(1+\beta)\E[(X-m)_+]-d$ is decreasing in both $d$ and $m$, whereas $\Delta(d;U_m)=(1+\beta)\E[X\wedge m]-\beta\E[X\wedge d]-d$ is decreasing in $d$ and increasing in $m$. In both cases, $\Delta(\ex_\alpha(X);X)=0$.

We first derive a common structural result for $d_0\in[0,M]$ fixed. For $k\in[0,\infty)$ and $t<d_0$, we have $w_2(t)+kw_1(t)=\Phi_k(S(t))$, where
$
\Phi_k(u)=1+ku-(1+k)(1+\theta)g(u).
$
Then $\Phi_k(0)=1$ and $\Phi_k(1)=-\theta(1+k)\le0$. If $g$ is concave, then $\Phi_k$ is convex; if $g$ is convex, then $\Phi_k$ is concave. In both cases, the sets $\{u\in[0,1):\Phi_k(u)<0\}$ and $\{u\in[0,1):\Phi_k(u)\le0\}$ are upper subintervals of $[0,1)$. On $\{t:S(t)=1\}$, we have $w_1=w_2=-\theta\le0$, so we may set $q=1$ there. Since $S$ is decreasing, the rule of Theorem~\ref{thm:5.1} on $[0,d_0)$ is therefore of the form $q=\id_{[0,d)}$ for some $d\le d_0$. For $k_1=\infty$, the set where $q=1$ is the union over $k<\infty$ of the sets above, using $w_2\ge w_1$, and the equality set $\{w_1=w_2=0\}$ is irrelevant. Hence:
\begin{equation}\label{eq:lower-part}
\text{on }[0,d_0),\ \text{an optimal marginal retention can be chosen as }\id_{[0,d)}\ \text{for some } d\le d_0.
\end{equation}
For $t\in[d_0,M)$, the rule of Theorem~\ref{thm:5.1} gives $q=1$ if $g(S)/S>(1+\beta)/((1+k_2)(1+\theta))$ and $q=0$ if the reverse strict inequality holds.

\begin{proof}[Proof of Proposition \ref{prop:concave-distortion}]
Since $g$ is concave, $g(u)\ge u$, and $u\mapsto g(u)/u$ is decreasing. Hence $t\mapsto g(S(t))/S(t)$ is increasing on $[0,M)$, and so is $\kappa/S$. In particular, $\kappa$ changes sign at most once, from negative to nonnegative.

We first reduce the problem to retentions of the form $W_{d,m}$. Fix $d_0\in[0,M]$. By the observation after \eqref{eq:lower-part}, the set where $q=1$ on $[d_0,M)$ is an upper subinterval, and the equality set lies immediately below it. On the equality set, $w_1=k_2(-w_2)$, so $G_1$ and $G_2$ depend on $q$ there only through $\int g(S)q\,\d t$. As in the proof of Proposition~\ref{prop:5}, $\id_{\{t\le c_2\}}$ can be replaced by $\id_{\{t>\widetilde c_2\}}$ without changing $G_1$ or $G_2$. Together with \eqref{eq:lower-part}, an optimal retention is $W_{d,m}$ with $d\le d_0\le m\le M$. Since $W_{d,m}(d_0)=d$, we have $G_i(d_0;W_{d,m})=H_i(d;W_{d,m})$. Conversely, each pair $(d,W_{d,m})$ with $d\le m$ is feasible in \eqref{eq:obj_variational2}. By Lemma~\ref{lem:4}, \eqref{eq:obj_variational2} is therefore equivalent to
\[
\inf_{0\le d\le m\le M}\bigl\{H_1(d;W_{d,m})\vee H_2(d;W_{d,m})\bigr\}.
\]
By \eqref{eq:J-W}, $\partial_m^+H_1(d;W_{d,m})=\kappa(m)$ and $\partial_m^+H_2(d;W_{d,m})=(1+\theta)g(S(m))\ge0$.

(i) Suppose that $\kappa(\ex_\alpha(X))\ge0$, and let $\overline m=\inf\{t\in[0,M]:\kappa(t)\ge0\}\le\ex_\alpha(X)$. Since $\kappa\ge0$ on $(\overline m,M)$, 
if $m>\bar m\vee d,$
replacing $m$ by $\overline m\vee d$ decreases both $H_1$ and $H_2$. If $d\ge\overline m$, this yields $W_{d,d}=X$. If $d<m\le\overline m$, then $d,m\le\ex_\alpha(X)$, and hence $\Delta(d;W_{d,m})\ge\Delta(\ex_\alpha(X);X)=0$, so the objective equals $H_1(d;W_{d,m})$. By \eqref{eq:J-W},
\[
H_1(d;W_{d,m})-H_1(\ex_\alpha(X);X)
=\int_d^m\bigl((1+\theta)g(S)-S\bigr)\,\d t+\beta\int_m^{\ex_\alpha(X)}S\,\d t\ge0,
\]
and the objective at $(\ex_\alpha(X),X)$ equals $H_1(\ex_\alpha(X);X)$. Hence no insurance is optimal.

(ii) Suppose that $\kappa(\ex_\alpha(X))<0$. Then $\kappa<0$ on $[0,\widehat m)$ and $\kappa\ge0$ on $(\widehat m,M)$. We restrict the range of $(d,m)$ in three steps. First, if $d>\ex_\alpha(X)$, then $\Delta(d;W_{d,m})\le\Delta(d;X)<0$, and
\[
H_2(d;W_{d,m})-H_2(\ex_\alpha(X);X)=d-\ex_\alpha(X)+(1+\theta)\int_d^m g(S)\,\d t\ge0,
\]
where the objective at $(\ex_\alpha(X),X)$ equals $H_2(\ex_\alpha(X);X)$. Hence we may take $d\le\ex_\alpha(X)$. Second, if $m>\widehat m$, then replacing $m$ by $\widehat m$ decreases both $H_1$ and $H_2$. Third, if $m<\ex_\alpha(X)$, then $\Delta(d;W_{d,\widetilde m})\ge0$ for all $\widetilde m\in[m,\ex_\alpha(X)]$, so the objective equals $H_1$, which is decreasing in $m$ on $[0,\widehat m)$. Hence we may take $m\ge\ex_\alpha(X)$. Therefore, it suffices to consider $d\in[0,\ex_\alpha(X)]$ and $m\in[\ex_\alpha(X),\widehat m]$, on which $H_1$ is decreasing and $H_2$ is increasing in $m$.

Since $\Delta(\ex_\alpha(X);W_{\ex_\alpha(X),\widehat m})\le0\le(1+\beta)\E[(X-\widehat m)_+]=\Delta(0;W_{0,\widehat m})$, $\widehat d$ is well defined and $\Delta(\widehat d;W_{\widehat d,\widehat m})=0$. If $d<\widehat d$, then $\Delta(d;W_{d,m})\ge\Delta(d;W_{d,\widehat m})>0$, so the objective is
$
H_1(d;W_{d,m})\ge H_1(d;W_{d,\widehat m})\ge H_1(\widehat d;W_{\widehat d,\widehat m}),
$
where the last inequality follows from $\partial_d^+H_1(d;W_{d,\widehat m})=S(d)-(1+\theta)g(S(d))\le0$. The right-hand side is the objective at $(\widehat d,W_{\widehat d,\widehat m})$, so we may take $d\ge\widehat d$. For $d\in[\widehat d,\ex_\alpha(X)]$, we have $\Delta(d;W_{d,\ex_\alpha(X)})\ge0\ge\Delta(d;W_{d,\widehat m})$, so $m(d)$ satisfies $\Delta(d;W_{d,m(d)})=0$. By the monotonicity in $m$, $W_{d,m(d)}$ is optimal for fixed $d$, with value $H_2(d;W_{d,m(d)})$.
%
\end{proof}

\begin{proof}[Proof of Proposition \ref{prop:5.3}]
Since $g$ is convex, $g(u)\le u$, and $u\mapsto g(u)/u$ is increasing. Hence $t\mapsto g(S(t))/S(t)$ is decreasing on $[0,M)$, so $\kappa\ge0$ on $[0,\widehat m)$ and $\kappa<0$ on $(\widehat m,M)$.

We first reduce the problem to retentions of the form $U_m$. Fix $d_0\in[0,M]$. By the observation after \eqref{eq:lower-part}, the set where $q=1$ on $[d_0,M)$ is now an initial subinterval, followed by the equality set. Together with \eqref{eq:lower-part}, an optimal retention is
$
R(x)=x\wedge d+(x\wedge m-d_0)_+
$
with $d\le d_0\le m\le M$, so that $R(d_0)=d$ and $G_i(d_0;R)=H_i(d;R)$. Choose $\overline m\in[d,m]$ with $\int_d^{\overline m}S\,\d t=\int_{d_0}^mS\,\d t$. Then $U_{\overline m}$ and $R$ have the same values of $\E[\cdot]$ and $\E[(\cdot-d)_+]$, and
\[
\E^\Q[U_{\overline m}(X)]-\E^\Q[R(X)]
=\int_d^{d_0\wedge\overline m}\frac{g(S)}{S}S\,\d t-\int_{d_0\vee\overline m}^m\frac{g(S)}{S}S\,\d t\ge0,
\]
because the two integrals of $S$ coincide and $g(S)/S$ is decreasing. Hence $H_i(d;U_{\overline m})\le H_i(d;R)$ for $i=1,2$. As in the proof of Proposition~\ref{prop:concave-distortion}, \eqref{eq:obj_variational2} is therefore equivalent to
\[
\inf_{0\le d\le m\le M}\bigl\{H_1(d;U_m)\vee H_2(d;U_m)\bigr\}.
\]
By \eqref{eq:J-W}, $\partial_m^+H_1(d;U_m)=-\kappa(m)$ and $\partial_m^+H_2(d;U_m)=-(1+\theta)g(S(m))\le0$. Hence both decrease in $m$ on $[d,\widehat m)$, and we may take $m\ge\widehat m\vee d$. On this range, $H_1$ is increasing and $H_2$ is decreasing in $m$. If $\widehat m=\infty$, the reduction leaves only $U_\infty$,
and $\widehat d=\ex_\alpha(X)$. In this case no insurance is
optimal. Henceforth suppose that $\widehat m<\infty$.

If $d>\ex_\alpha(X)$, then $\Delta(d;U_m)\le\Delta(d;X)<0$, and the objective is $H_2(d;U_m)\ge H_2(d;X)>H_2(\ex_\alpha(X);X)$, which is the objective at $(\ex_\alpha(X),X)$. Hence we may take $d\le\ex_\alpha(X)$. Since $\Delta(0;U_{\widehat m})=(1+\beta)\E[X\wedge\widehat m]\ge0\ge\Delta(\ex_\alpha(X);U_{\widehat m})$, $\widehat d$ is well defined and $\Delta(\widehat d;U_{\widehat m})=0$. Moreover, $\widehat d\le\widehat m$, since $\Delta(\widehat m;U_{\widehat m})=\E[X\wedge\widehat m]-\widehat m\le0$. If $d<\widehat d$, then $\Delta(d;U_m)\ge\Delta(d;U_{\widehat m})>0$ for $m\ge\widehat m$, so the objective is
$
H_1(d;U_m)\ge H_1(d;U_{\widehat m})\ge H_1(\widehat d;U_{\widehat m}),
$
where the last inequality follows from $\partial_d^+H_1(d;U_{\widehat m})=-\beta S(d)\le0$. Hence we may take $d\ge\widehat d$. For $d\in[\widehat d,\ex_\alpha(X)]$, we have $\Delta(d;U_{\widehat m\vee d})\le0\le\Delta(d;U_M)$, so $m(d)$ satisfies $\Delta(d;U_{m(d)})=0$, and $U_{m(d)}$ is optimal for fixed $d$, with value $H_2(d;U_{m(d)})$.

It remains to minimize $d\mapsto H_2(d;U_{m(d)})$ over $[\widehat d,\ex_\alpha(X)]$. The equation $\Delta(d;U_{m(d)})=0$ reads
$
(1+\beta)\E[X\wedge m(d)]=d+\beta\E[X\wedge d].
$
 If $\widehat m=+\infty,$ the no-insurance retention $U_{\infty}$ is the only required candidate and $\widehat d=\ex_\alpha(X)$. Otherwise,
for $d<\ex_\alpha(X)$, the right-hand side is strictly smaller than $(1+\beta)\E[X]$ by \eqref{ex:rep}, so $m(d)<M$. Hence $m(\cdot)$ is continuous and strictly increasing on $[\widehat d,\ex_\alpha(X))$, with
$
m'_+(d)=(1+\beta S(d))/\bigl((1+\beta)S(m(d))\bigr).
$
By \eqref{eq:J-W} and the right-continuity of $g(S)=S_X^\Q$,
\[
\bigl(H_2(d;U_{m(d)})\bigr)'_+
=1-\frac{1+\theta}{1+\beta}\bigl(1+\beta S(d)\bigr)\frac{g(S(m(d)))}{S(m(d))}.
\]
Both $d\mapsto1+\beta S(d)$ and $d\mapsto g(S(m(d)))/S(m(d))$ are nonnegative and decreasing, so the right derivative is increasing in $d$. Since $H_2(d;U_{m(d)})$ is continuous on $[\widehat d,\ex_\alpha(X)]$, $d^*$ in the statement is a minimizer.
\end{proof}

\section{Proofs of Section \ref{sec:6}}

\begin{proof}[Proof of Proposition~\ref{prop:local-dominance}]
By translation invariance and $\E[f(X)]=\E[X]-\E[R_f(X)]$, the optimal value of \eqref{eq:obj_general1} is $(1+\theta)\E[X]+\mathcal V_1$, and the optimal value of \eqref{eq:obj_variational} is $\mathcal V_2$, where
\[
\mathcal V_1=\inf_{R\in\mathcal F}\bigl\{\exd_\alpha(R(X))-(1+\theta)\E[R(X)]\bigr\}
\quad\text{and}\quad
\mathcal V_2=\inf_{d\in[0,\exd_\alpha(X)]}\inf_{R\in\mathcal F}\{H_1(d;R)\vee H_2(d;R)\}.
\]

For any $R\in\mathcal F$, let $d=\exd_\alpha(R(X))$. Then $d\le\exd_\alpha(X)$ by monotonicity, and \eqref{eq:ex0} gives $\Delta(d;R)=0$. Hence $H_1(d;R)=H_2(d;R)=\exd_\alpha(R(X))-(1+\theta)\E[R(X)]$, and therefore $\mathcal V_2\le\mathcal V_1$.

For the reverse inequality, we show that in computing $\mathcal V_2$ it suffices to consider pairs $(d,R)$ with $\Delta(d;R)=0$. Fix $d\in[0,\exd_\alpha(X)]$. The proofs of Theorem~\ref{thm2} and of the inner problem in Proposition~\ref{prop:4.3} do not use the condition $\alpha\Q\ge(1-\alpha)\P$, and $\exd_\alpha(X\wedge M_\P)=\exd_\alpha(X)$ since $M_\P=M_\Q$. Hence, if $\Delta(d;R_{0,0})<0$, there is an optimal $R_{k,c}$ with $\Delta(d;R_{k,c})=0$. Suppose that $\Delta(d;R_{0,0})\ge0$, so that $R_{0,0}$, constructed with the given $d$, is optimal. By \eqref{eq:H-layers},
\begin{align*}
H_1(d;R_{0,0})&=-\theta\int_0^dS_X^\P(t)\,\d t+\int_d^{M_\P}\psi(t)\id_{\{\psi(t)<0\}}S_X^\P(t)\,\d t,\\
\Delta(d;R_{0,0})&=\frac{\alpha}{1-\alpha}\int_d^{M_\P}\id_{\{\psi(t)<0\}}S_X^\Q(t)\,\d t-\E[(d-X)_+].
\end{align*}
The local tail dominance condition implies $\psi(t)\ge-\theta$ for $0\le t<\exd_\alpha(X)$, where $\psi$ is defined. Hence $d\mapsto H_1(d;R_{0,0})$ is decreasing on $[0,\exd_\alpha(X)]$, since it is absolutely continuous with derivative $-(\theta+\psi\id_{\{\psi<0\}})S_X^\P\le0$ almost everywhere. Moreover, $d\mapsto\Delta(d;R_{0,0})$ is continuous and decreasing, and $\Delta(\exd_\alpha(X);R_{0,0})\le\Delta(\exd_\alpha(X);X)=0$. Thus, if $\Delta(d;R_{0,0})>0$, there exists $\widetilde d\in(d,\exd_\alpha(X)]$ with $\Delta(\widetilde d;R_{0,0})=0$, where $R_{0,0}$ is now constructed with $\widetilde d$, and replacing $d$ by $\widetilde d$ does not increase the objective.

For every pair $(d,R)$ with $\Delta(d;R)=0$, Proposition~\ref{pro:unique} gives $d=\exd_\alpha(R(X))$, and hence $H_1(d;R)\vee H_2(d;R)=\exd_\alpha(R(X))-(1+\theta)\E[R(X)]\ge\mathcal V_1$. Therefore, $\mathcal V_2\ge\mathcal V_1$.

Now suppose that $f$ solves \eqref{eq:obj_general1}. Taking $d^*=\exd_\alpha(R_f(X))$ gives a feasible pair satisfying $\Delta(d^*;R_f)=0$, as shown above. Its objective value in \eqref{eq:obj_variational} is $\mathcal V_1=\mathcal V_2$, so the pair is optimal. Conversely, if $(d^*,R_f)$ solves \eqref{eq:obj_variational} and $\Delta(d^*;R_f)=0$, then its objective value equals $\exd_\alpha(R_f(X))-(1+\theta)\E[R_f(X)]$. Since this equals $\mathcal V_2=\mathcal V_1$, adding $(1+\theta)\E[X]$ gives the optimal value of \eqref{eq:obj_general1} at $f$.
\end{proof}

\end{document}